\documentclass[final,5p,times,twocolumn,authoryear]{elsarticle}
\usepackage{lineno}
\usepackage{lipsum}
\usepackage{ulem}
\usepackage{amsfonts}
\usepackage{amsthm}
\usepackage{amsmath,amssymb}

\usepackage[labelfont=bf]{caption}

\usepackage{xcolor}

\biboptions{authoryear}
\usepackage{url}

\journal{arXiv}
\begin{document}
\begin{frontmatter}
\title{Dopamine dynamics in decision-making processes of the basal ganglia: review, reconciliation, and open problems}
\affiliation[UIB]{Department of Mathematics and Computer Science, Universitat de les Illes Balears, Palma, Illes Balears, Spain}
\affiliation[IACC]{Institute of Applied Computing and Community Code, Palma, Illes Balears, Spain}
\affiliation[NBC]{Center for the Neural Basis of Cognition, Pittsburgh, Pennsylvania, United States of America}
\affiliation[UP]{Department of Mathematics, University of Pittsburgh, Pittsburgh, Pennsylvania, United States of America}
\affiliation[CMU]{Department of Psychology \& Neuroscience Institute, Carnegie Mellon University, Pittsburgh, Pennsylvania, United States of America}

\author[UIB,IACC]{Alex Gwyn O'Hare}
\author[NBC,UP]{Jonathan E. Rubin}
\author[NBC,CMU]{Timothy Verstynen}
\author[UIB,IACC]{Catalina Vich}

\begin{abstract}
    
    Dopamine (DA) is widely held to be the key neuromodulator responsible for encoding factors such as motivation, salience, reward rate, and encounters with unexpected rewards. It is also implicated in a variety of pathological conditions, ranging from Parkinson's disease to ludopathy (gambling addiction). Yet despite nearly seventy years of DA research, a precise delineation of its functions in the brain and the mechanisms by which DA acts have yet to be definitively determined. Furthermore, recent developments in high temporal resolution observational techniques (e.g., fibre photometry) have characterised the phenomenon of ramping in the extracellular DA signal, revealing a complexity that goes beyond the classic two component model of tonic-phasic DA. By integrating the anatomy of the basal ganglia's dopaminergic pathways, the electrophysiological properties of DA neurons, and empirical evidence for DA's roles in decision-making, we aim to reconcile traditional and emerging views of DA function in the midbrain. In particular, we focus on what we see as the two fundamental questions for advancing our understanding of DA and its influence on behaviour: how is DA-encoded information integrated across the striatum to guide action selection and what mechanisms give rise to ramping DA signals? In addition to a review and reconciliation of these problems at the frontiers of research, we will provide some novel falsifiable hypotheses.

\end{abstract}


\end{frontmatter}

\section{Introduction} 
    \label{sec:int}

Dopamine (DA) has long been recognised to play an essential role in modulating behaviour in species throughout the animal kingdom, both vertebrate \citep{ichinose2017behavioural, schultz2007behavioural, brombergMartin2010dopamine, smeets2000catecholamine} and invertebrate \citep{vidal2012conserved, burke2012layered}. Indeed, DA is held to be the key neurotransmitter responsible for delivering a neural response to rewards (see Sec.~\ref{sec:phasic}), as well as modulating motivation \citep{brombergMartin2010dopamine, bogacz2017reinforcement, berke2018dopamine, sarno2022dopamine, hamid2016mesolimbic}, salience \citep{berridge2025incentive, chen2021salience, lahera2013salience}, vigour \citep{beierholm2013dopamine, niv2007tonic} and aversion \citep{matsumoto2016midbrain, brombergMartin2010dopamine, tsutsui2025dopamine}. In humans and non-human primates, DA is also widely implicated in pathological conditions such as Parkinson's disease \citep{carlsson1983are, zhou2016chapter}, Tourette's syndrome \citep{maia2018dopaminergic}, Alzheimer's disease \citep{martorana2014dopamine}, attention-deficit-hyperactivity-disorder \citep{macdonald2024dopamine}, drug addiction \citep{melis2005dopamine}, ludopathy (i.e., gambling addictions) \citep{clark2013pathological}, and schizophrenia \citep{carlsson2006dopaminergic}. The critical importance of DA in modulating the nervous systems of animals is indisputable, but there is an unfortunate tendency both in the popular media and the academic  literature to treat DA as neuroscience's version of "42" \citep{adams1979hitchhikers} -- both the answer to all neuroscientific problems and the cause of all related pathologies \citep{bbc2019dopamine, bbc2025risky, guardian2021dopamine, cnn2020brainonlove}. Of course, DA is not the sole protagonist in the narrative of behavioural regulation and maintenance of normative brain function. It is but a single neuromodulator amongst a plethora of others that all interact and play significant roles in guiding behaviour. Rather than attempting to infer the exact functions of DA within a specific psychological or physiological context, it is perhaps of greater use to first discern \textit{how} DA acts, from a mechanistic standpoint, within the broad network of pathways that it impacts, as well as in the complex processes of decision-making. One of the central aims of this review is to provide an up-to-date, objective account of what the literature can tell us about DA dynamics within the site of DA's highest abundance in vertebrates, the basal ganglia. 

Ever since the landmark studies of the electrophysiology of DA neurons by Grace and Bunney \citep{grace1984control, grace1984control2, grace1995tonic} during the late twentieth century, the central dogma of DA dynamics has been that it has two modes: an extracellular \textit{tonic} baseline and \textit{phasic} transients, each of which is purported to serve distinct roles in decision-making. Phasic DA is thought to encode \textit{reward prediction errors} (RPEs) \citep{schultz1997neural} and tonic DA is believed to represent average reward over some time period \citep{niv2007tonic}. Empirical evidence from experimental studies supports the view that DA signals RPEs to spiny projection neurons (SPNs) in the striatum (within the basal ganglia), in response to both tangible \citep{schultz1997neural, schultz1998predictive, schultz2015neuronal, wise2006role} and non-tangible \citep{young2001cellular, telzer2010gaining, izuma2008processing} rewards. RPEs are a key component of reinforcement learning, defined as the discrepancy between the expected reward and the actual reward received. Though this theory has been the central dogma of phasic DA since its inception, there is still no conclusive empirically-backed explanation of how RPE is encoded in the neural circuitry. Here we will present a falsifiable hypothesis of such a mechanism that aligns with incumbent observations from experimental data, and may also provide an explanation for the origin of DA ramping -- the recently observed phenomenon of a temporally continuous DA signal over a wide range of concentrations (from tonic to phasic levels).

It has been postulated that tonic DA level acts as a modulatory influence on phasic responses, through effects on the highly sensitive synthesis- and release-modulating autoreceptors of DA neurons, while remaining at a low enough concentration to have comparatively little effect on DA receptors of the postsynaptic dendrite relative to phasic release \citep{grace1995tonic}. The central idea, as further validated in later experimental work \citep{schultz2007behavioural, dreyer2010tonic}, is that tonic DA can act on high-affinity D2 receptors, whilst phasic DA affects primarily the low-affinity D1 receptors. Recent analysis of receptor dynamics in the context of their relative levels of abundance in addition to their affinities, however, has challenged this assumption \citep{gurney2015new, hunger2020abundance}. Furthermore, traditional models have implicitly assumed that DA signals are global, affecting all areas of the striatum indiscriminately \citep{schultz1998predictive}. This viewpoint has been called into question, with suggestions that DA signals across the segregated functional regions of the striatum operate on different timescales \citep{mohebi2024dopamine}, that DA can propagate as waves across the striatum (spatially propagating, but not spatially indiscriminate) \citep{hamid2021wave}, and that DA release may be facilitated locally via cholinergic interneurons \citep{matityahu2023acetylcholine}. The classical view of slowly-changing homogeneous tonic DA levels has also been disputed, with some evidence suggesting rather the existence of high-precision spatio-temporal DA dynamics \citep{liu2021spatial}. Extrapolating and consolidating the core objective, uncontroversial facts about the mechanistic effects of DA on the decision-making circuitry of the basal ganglia, we introduce an original explanation for how DA may act to modulate the speed-accuracy trade-off.
    
To a large extent, the discrepancies between traditional and emerging ideas of DA function arise from advances in experimental and observational techniques that have allowed higher resolution recording of DA signals, both spatially and temporally. A recent observation that strongly conflicts with the traditional tonic-phasic model of DA is the observation of ramping of the DA signal, a phenomenon that has only recently been brought to light with the enhanced temporal resolution of DA recordings afforded by innovations in fast-scan cyclic voltammetry and fibre photometry \citep{berke2018dopamine}. Contrary to what appeared to be a clear distinction between tonic and phasic modes of DA given their distinct modes of firing in cellular recordings, and distinct concentrations in extracellular recordings, ramping introduces an ambiguity in that it occurs across the complete range of concentrations, and the relation between firing activity and change in concentration associated with ramping is unclear.

Indeed, the revelation of such ramping signals has called into question whether there is even such a thing as tonic DA, or whether the notion of a baseline ``tonic'' level was merely due to effective averaging induced by the low temporal resolution of older recording methods. The precise factors underlying and shaping the ramping DA signal and how it relates to the classical tonic-phasic model represent key open questions in DA research. Here, we will suggest possible answers and attempt to provide reconciliation between these two disparate views of DA dynamics. 

For the past two decades, the predominant hypothesis has been the so-called ``ascending spiral'' model proposed by Haber and colleagues \citep{haber2000striatonigrostriatal, haber2010reward}, which has done much to further our understanding. As we will discuss, however, current comprehension of midbrain connectivity and DA signalling challenges this view and there is a need for an updated theory. In addressing this open question of how spatio-temporally distinct DA-encoded information is integrated across the striatum to impact action selection, we present a novel conceptual framework that posits the dorsolateral striatum as a central node through which such information is integrated.

Beginning by providing a brief account of the neuroanatomy of DA, we will focus on the two main dopaminergic pathways of the basal ganglia and the electrophysiological properties of DA neurons (Sec.~\ref{sec:neuroanatomy}). The former topic provides context for the roles of DA in the canonical cortico-basal ganglia-thalamic (CBGT) pathways, which we subsequently present in Section 3, whilst the latter drives us to a discussion of the tonic-phasic model of DA (Sec.~\ref{sec:electrophysiology}). In our assessment of current theories about DA's role in the CBGT pathways, we will discuss the specific functions that have been attributed to both phasic and tonic DA and provide some clarity about where the discrepancies between these different theories lie. Subsequently, in Sec.~\ref{sec:ramping}, we will discuss the recently observed phenomenon of DA ramping, including the experimental innovations that have led to its discovery and ideas about its possible source. Here we will also attempt to reconcile such observations of a continuously evolving DA signal with the classical notion of a tonic baseline. We conclude by addressing the more fundamental and challenging question of how DA-encoded information is integrated across the striatum and suggest directions for future research (Sec.~\ref{sec: instratriatal integration}).

\section{The neuroanatomy of dopamine}
    \label{sec:neuroanatomy}
Whilst the anatomical study of the basal ganglia dates back at least to the 17th century, with Thomas Willis's original description of the corpus striatum \citep{steiner2016handbook}, DA was first discovered in the human brain in the mid-20th century, via early analysis chiefly pioneered by Carlsson and colleagues \citep{carlsson19573, bjorklund2007fifty}. Although our knowledge about DA has accumulated rapidly since then, a concise, mechanistic theory of its functions has not yet been established, with new experimental evidence often conflicting with incumbent hypotheses \citep{berke2018dopamine}. In this synthesis and reconciliation of past discoveries and the frontiers of DA research, we aim to suggest a direction for such a theory.
    
Rather than starting with DA function, therefore, we feel it is more instructive to first consider the source of DA and its targets, which comprise  the neuroanatomy of DA pathways. While it is unavoidable to include a brief mention of DA function in our discussion of dopaminergic pathways, our primary aim in this section is to lay out an overview of the structural aspects of DA, from the arrangement of dopaminergic neurons in the brain to the subcellular organisation of DA receptors. 
    
\subsection{Dopaminergic pathways}
        \label{sec:DA pathways}

        \begin{figure*}
            \centering
            \includegraphics[width=1\linewidth]{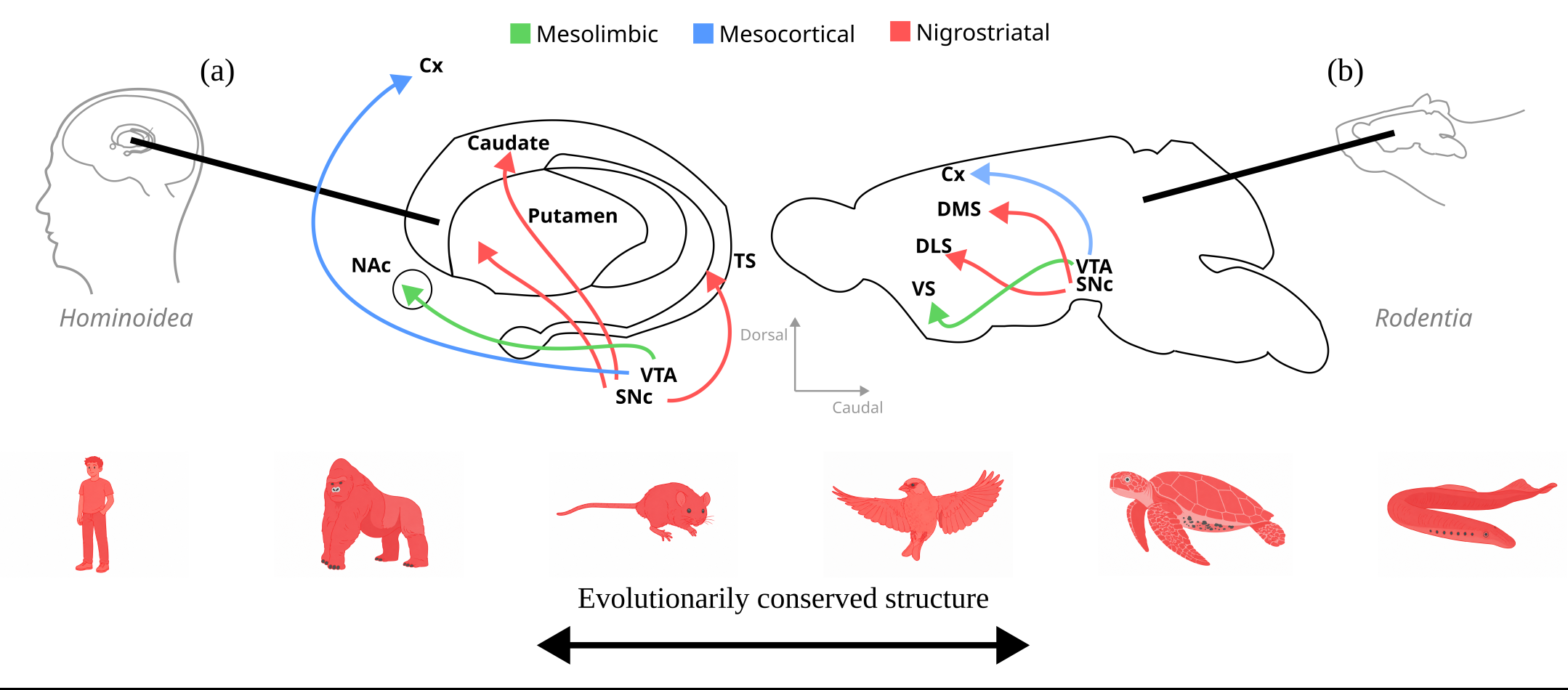}
            \caption{Simplified schematic representations of the mesocortical, mesolimbic, and nigrostriatal dopaminergic pathways in \textit{hominoidea} and \textit{rodentia}. Cx: cortex, DLS: dorso-lateral striatum, DMS: dorso-medial striatum, VS: ventral striatum, TS: tail of striatum, NAc: nucleus accumbens, Th: thalamus, SNc: substantia nigra pars compacta, VTA: ventral tegmental area.}
            \label{fig:DApaths}
        \end{figure*}
        
The discovery and classification of the catecholamine (the family of neurotransmitters to which DA belongs) neurons was undertaken by Dahlstr\"{o}m and Fuxe in 1965 \citep{dahlstrom1965evidence} using histofluorescence techniques. In this study, they showed that dopaminergic projections originate from two major nuclei of the basal ganglia, the substantia nigra (SN) and the ventral tegmental area (VTA) (see Fig.~\ref{fig:DApaths}), that contain the A9 and A10 subgroups of DA neurons, respectively. Overlapping with and between the SN and VTA is the retrorubral field, composed of the A8 subgroup of DA neurons.  Subsequent studies have shown that, in addition to differences in their anatomical distribution and projections, these neuronal subgroups have distinct electrophysiological and biochemical properties. Most notably, A9 neurons have higher levels of DA transporter (DAT) expression than A10. For completeness, note that the catecholamine subgroups A1-A7 are noradrenaline neurons, and those beyond A10 are smaller DA neuron groups in regions beyond the scope of this discussion, eg. retina, peripheral nervous system \citep{dahlstrom1965evidence, bjorklund2007dopamine}.

The nigrostriatal, mesolimbic, and mesocortical pathways (see red, green, and blue connections, respectively, in Fig.~\ref{fig:DApaths}), are composed of projections from SNc to striatum, VTA to striatum, and VTA to cortex, respectively.  These three pathways, each of which plays a unique role in decision-making processes, comprise the majority of DA neurons in the brain and are the focus of our exposition. It should be noted, however, that several other important dopaminergic pathways with diverse functions exist, such as the tuberoinfundibular pathway that projects from the arcuate nucleus to the pituitary gland \citep{stagkourakis2019dopamine} as well as nigrocortical projections \citep{uchida2012whole}. 

The substantia nigra, literally translated from Latin as ``black substance'', is located in the midbrain tegmentum and is divided into two separate functional and anatomical subregions: the substantia nigra pars reticulata (SNr) and the substantia nigra pars compacta (SNc). The latter is one of the two major hubs of DA cells, the distinctive blackness of which is due to DA neurons' characteristic neuromelanin pigmentation. The distinction between the SNr and SNc was first identified by Ramon y C\'ajal around the start of the 20th century \citep{ramonycajal1910histologie}. C\'ajal referred to what are now known as the SNc and SNr as the superior cell-rich and inferior cell-sparse zones of the substantia nigra, respectively. Subsequent observations of the distinct functional anatomy of these two regions have provided justification to maintain this distinction.
            
The SNr borders the internal segment of the globus pallidus (GPi) and together they are considered the predominant ``output'' portions of the basal ganglia \citep{crossman2000neuroanatomy}. The SNr and GPi are primarily composed of GABAergic neurons, although a small minority of DAergic neurons within SNr have also been identified \citep{oertel1982two}. The main axonal projections of the GABAergic GPi/SNr neurons target the thalamus, which in turn signals to the frontal cortical areas involved in the planning and execution of movement \citep{antal2014substantia}. The SNr also projects to the pedunculopontine nucleus (PPN) \citep{french2018review} and superior colliculus (SC) \citep{hikosaka2000role}, involved in the orientation of movements and the generation of eye movements, respectively. The SNr plays an important role in regulating dopaminergic activity in the striatum as the source of intranigral GABAergic inhibition to SNc DA neurons \citep{tepper1995gabaa}. The main inhibitory inputs to SNr come from the dorsal striatum (DS), comprising the caudate nucleus and putamen, as well as from the globus pallidus externa (GPe) \citep{zhou2011intrinsic}. The main excitatory glutamatergic inputs to SNr come from the subthalamic nucleus (STN) \citep{zhou2016chapter}.
        
The SNc comprises a majority population of dopamiergic neurons with a minority population of GABAergic neurons and is the origin of the nigrostriatal pathway. The main efferent projections of the SNc are to the DS, STN, and GPe \citep{guatteo2009substantia}. The SNc shares input nuclei with the SNr, receiving inhibitory inputs from DS and GPe as well as SNr and excitatory inputs from STN. Additionally,  glutamatergic inputs from the somatosensory cortex and GABAergic inputs from the central nucleus of the amygdala to the SNc have been observed \citep{uchida2012whole}. 
        
The majority of the striatum is composed of SPNs (often also called medium spiny neurons, MSNs), which are classified into two main subgroups: those belonging to the direct pathway of the cortico-basal-ganglia-thalamic (CBGT) loop, or dSPNs, and those of the indirect pathway of the CBGT loop, or iSPNs (see Sec.~\ref{sec: decision-making} for discussion of CBGT pathways and Fig. ~\ref{fig:cbgtbandit} for a schematic representation). They differ functionally and anatomically due to the more prominent expression of excitatory D1 DA receptors on the dSPNs and inhibitory D2 DA receptors on the iSPNs. In addition to SPNs, the striatum includes several populations of interneurons, most notably fast spiking interneurons (FSIs) and cholinergic interneurons (CINs). Cholinergic interneurons are of particular interest, as they have been shown to affect DA dynamics in a number of ways, such as modulating axonal release of DA (see Sec.~\ref{sec: search for the origins of ramping}), and governing corticostriatal eligibility for plasticity (see Sec.~\ref{sec:phasic}.

The striatum features distinct tissue compartments in what is termed a striosome (or patch) and matrix arrangement, originally identified from the distribution of neurotransmitter-related substances \citep{parent1995functional}, with a matrix-to-striosome ratio of approximately 85:15 \citep{marecek2024analysis}. Studies have also shown the striosome and matrix to have distinct embryologic origins, surface protein expression, and functional connectivity \citep{waugh2022MRI}. While dSPNs and iSPNs are present in both compartments, there is evidence to suggest that the striosome is slightly higher enrichment of dSPNs compared to the matrix \citep{mcgregor2019functionally}. The matrix is distributed across the striatum and receives its afferents mainly from somatosensory and motor cortical regions, as well as the dorsal SNc and VTA. Striosomes are most prevalent in the rostral, ventral, and medial striatum and receive afferents primarily from cortical regions associated with the limbic system, the SNr, and ventral SNc. Projections from striatum to SNc are only present in striosomal SPNs \citep{marecek2024analysis}. The main efferent connections of the striatum are to the GPi and SNr, via dSPNs, and to the GPe, via iSPNs (see Sec.~\ref{sec: decision-making} for full discussion).
        
Aside from the matrix-striosome divide, the striatum is also often divided into three main topological regions -- dorsolateral striatum (DLS), dorsomedial striatum (DMS), and ventral striatum (VS) -- that vary in functionality and connectivity. The DLS and DMS are associated with the nigrostriatal pathway. Cortical inputs to the DLS are primarily from the primary motor, premotor, supplementary motor, and sensory motor areas. Cortical inputs to the DMS are mainly from the dorsolateral prefrontal and lateral orbitofrontal areas. Due to the distinct cortical connectivity and experimental observations, DLS and DMS are thought to be associated with encoding motor-skill learning and goal-directed learning, respectively \citep{macpherson2019role}. It is important to note that while there is a homologous dorsomedial-dorsolateral segregation in primates (DMS and DLS may be loosely mapped to caudate and putamen in primates, respectively), the notion of a DLS-DMS segregation is primarily of relevance to rodents where a separation between putamen and caudate is less clear (and is thus dubbed the caudoputamen) \citep{hintiryan2016mouse}. In primates since such a distinction is clear, it is more convenient to simply distinguish between DS and VS and specify according to caudate/putamen anatomy (see \citep{alexander1986parallel, haber2016corticostriatal} for dedicated discussions of corticostriatal circuitry). Nevertheless, since the DMS-DLS distinction may be generalised across species, it will be the standard used in the rest of this work.

The DA cells that comprise the mesolimbic pathway originate in the ventral tegmental area and project to the ventral striatum, which is composed of the nucleus accumbens (NAc) as well as the rostroventral parts of the caudate and putamen. The VTA is a functionally and anatomically diverse region composed of approximately 60\% DAergic neurons, 35\% GABAergic neurons, and 5\% glutamate neurons \citep{cai2022anatomy}. It should be noted, however, that this is somewhat of an oversimplification; studies have also shown the existence of combinatorial DA-glutamate, DA-GABA, as well as cholinergic neurons in VTA (see \citep{morales2017ventral} for a full review). DAergic neurons from the VTA associated with the mesolimbic pathway terminate on SPNs in the nucleus accumbens (NAc). The DA neurons of the VTA receive inputs from a variety of brain regions including glutamatergic inputs from laterodorsal tegmentum, lateral habernula, anterior cortex (including medial prefrontal cortex), and dorsal raphe nucleus as well as both glutamatergic and GABAergic inputs from collaterals in the VTA \citep{morales2017ventral}. The VTA DA neurons that terminate on the NAc are those with inputs from laterodorsal tegmentum, dorsal raphe nucleus and VTA glutamatergic collaterals.

The NAc is composed of three major subnuclei: the core, lateral shell, and medial shell. The VS including the NAc receives cortical inputs from the anterior cingulate and medial prefrontal areas, which are associated with motivation and cognition, respectively, and both of which are also implicated in decision-making, amongst other functions. The VS differs from DS in that it also receives subcortical inputs from the amygdala and hippocampus \citep{macpherson2019role, haber2016corticostriatal}. Efferent projections from the VS include those to the GPi, GPe, SNr, SNc, VTA, lateral hypothalamus, pedunculopontine nucleus, and nucleus basalis \citep{haber2011neuroanatomy}. In terms of its function, the ventral striatum as part of the mesolimbic pathway is thought to be involved in value-encoding and has been implicated in control of Pavlovian conditioning, hedonic ``liking'', and ``wanting'' of rewards -- that is, incentive motivation \citep{berridge2007debate}.
        
The mesocortical pathway consists of DA neurons in the VTA projecting primarily to the frontal areas of the cortex, including orbitofrontal cortex, ventromedial and medial prefrontal cortex, and the anterior cingulate cortex \citep{boyle2023stress}. In close relation to the functions of the mesolimbic pathway, the mesocortical pathway is implicated in reward sensitivity and higher order cognitive processes linked to ``wanting'' \citep{boyle2023stress}.

Taken together, this neuroanatomical organisation affords several critical insights into DA function. The segregation of DA neurons into distinct nuclei and projection pathways, together with the organisation of their efferents and receptor expression, provides distinct channels through which DA can influence motor, cognitive, and motivational processes. In what has emerged as a canonical model of DA functionality in the striatum, it is held that DA in DLS, DMS, and VS has distinct roles \citep{haber2000striatonigrostriatal}. In DLS, by regulating the CBGT pathways (see Sec.~\ref{sec: decision-making}), DA contributes to reinforcement learning of motor actions and habitual behaviours. In DMS, DA is believed to influence cognitive processes and goal-oriented behaviours, for example deciding the cost/benefit trade-off of an action. Finally, in VS, DA is purported to encode motivation and value, enabling sustained effort towards long-term goals. How these distinct functions across striatum are integrated in decision-making processes, however, remains very much an open question, as will be discussed in Sec.~\ref{sec: instratriatal integration}. 

\subsection{Electrophysiology and signalling dynamics of dopamine neurons}
        \label{sec:electrophysiology}
        \begin{figure*}[htb!]
            \centering
            \includegraphics[width=1\linewidth]{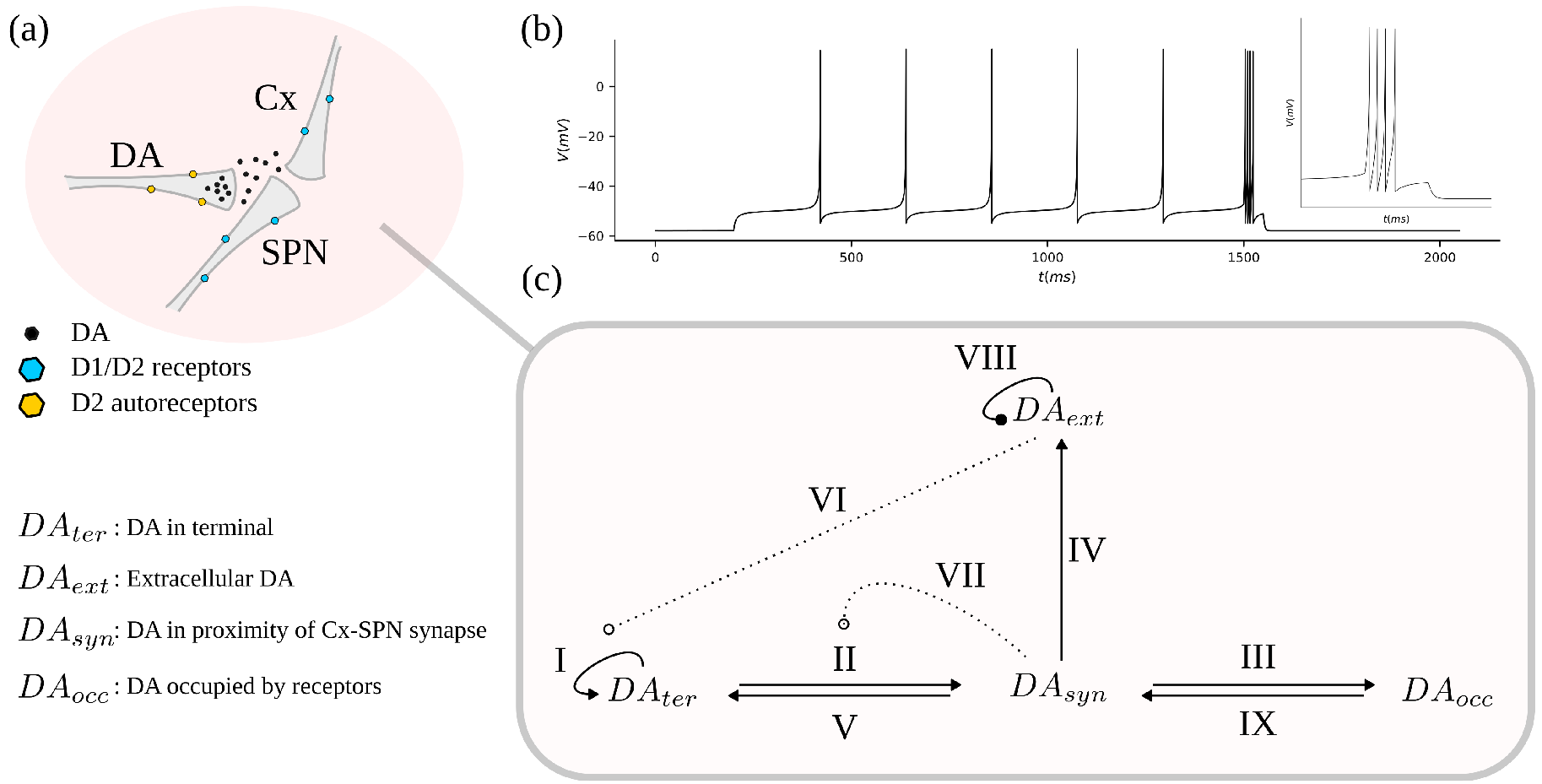}
            \caption{\textbf{Tonic and phasic modes of dopamine.} (a) Simplified diagram of a DA action on a corticostriatal synapse, representing the main principles of the tonic-phasic model, (b) tonic and phasic firing of dopamine neurons (simulated with relevant parameters using Izhekevich neurons \citep{izhikevich2003simple}), (c) schematic representation (adapted with permission from \cite{ohare2026four}) of the tonic-phasic model \citep{grace1995tonic}; I: DA is synthesised in the terminal of the DA neuron, II: DA is released as a result of phasic burst firing of the DA neuron into the proximity of corticostriatal synapses, III: some quantity of DA released occupies D1/D2 receptors of striatal neurons, IV: small quantity of DA is released into the extracellular space, V: released DA is rapidly reuptaken into the terminal, VI/VII: DA in the extracellular space acts on the synthesis and release modulating receptors of the DA neuron, VIII: the additional DA in the extracellular space is eventually reduced to baseline by reuptake via DA transporters, decay, etc., IX: DA occupied by striatal DA receptors is released back into the extracellular space.}
            \label{fig:tonicphasic}
        \end{figure*}
        
Our current understanding of electrophysiology and signalling of DA neurons derives primarily from \textit{in vivo} and \textit{in vitro} electrophysiological studies of DA in rodents and non-human primates. It is important to note that whilst several differences in the neuroanatomy of the basal ganglia and of DA neurons exist across these species, their primary characteristics, mechanisms of action, and inferred functions are posited mostly to agree. Rather, results tend to vary based on differences in observational methods (e.g., \textit{in vivo} vs. \textit{in vitro} cell recording) and in other experimental parameters (e.g., data collected from animals at rest vs. during a task or across different tasks).

Electrophysiological characterisation of DA neurons was first undertaken by Grace and Bunney in the 1980s \citep{grace1984control, grace1984control2} via  intracellular and extracellular \textit{in vivo} recordings of single cells in rodents. In these studies, two distinct firing patterns of DA neurons were observed, which gave rise to the concept of ``tonic'' versus ``phasic'' DA. It is useful to provide some disambiguation of these terms. In the aforementioned studies, tonic and phasic referred specifically to neuronal firing patterns. Since then however, notions of a ``tonic level'' of DA as well as tonic and phasic release and ``signals'' have been widely used, often without clear reference to the phenomena being described. Such distinctions are of particular importance to tonic DA where tonic firing of the DA neuron and tonic release of DA are not one to one, given that DA contributing to the (tonic) extracellular space may also be induced independent of firing (see Sec.~\ref{sec: search for the origins of ramping}).

As originally defined, tonic firing refers to the  pacemaker-like firing of DA neurons at approximately $1-8$Hz \citep{grace1984control} and is considered to be autonomously generated. Phasic (burst) firing typically has a frequency of $>15$Hz and consists of around $2-10$ spikes of progressively decreasing amplitude and increasing duration \citep{grace1984control2}. This activity is posited to be elicited by afferent inputs to a DA neuron. Specifically, it is thought that phasic firing in the VTA is driven by the pedunculopontine tegmentum and gated by laterodorsal tegmentum while in the SNc it is induced by input from the STN \citep{grace2007regulation}.

A tonic or baseline \textit{level} of DA (often simply labelled ``tonic DA'') refers to a persistent and low level of DA present in the extracellular space. The presence of tonic DA is widely recognised as a result of ``tonic release'' through axonal varicosities. In contrast, ``phasic release'' refers to DA that is released from the terminal of the DA neuron is rapidly re-uptaken by DATs (see Fig.~\ref{fig:tonicphasic}). There is evidence to suggest that such phasic release may contribute to tonic DA levels as a result of what is called ``spillover'' (diffusion) of DA from the synaptic cleft caused by a temporary saturation of DATs when DA neurons fire in synchrony \citep{liu2021spatial}. The synchrony of DA neurons in elevating the tonic DA level in this manner is crucial, given the observation that inducing burst firing of individual DA neurons leads to no discernable change in the extrasynaptic DA levels \textit{in vitro} \citep{grace2007regulation}. 

Finally, tonic and phasic DA ``signalling'' refer to the way in which DA transfers information to its afferents. Thus tonic signalling is communication from the DA neuron via the tonic (extracellular) level of DA to its target receptors on SPNs, and phasic signalling is communication from the DA neuron to its afferents via phasic firing induced DA release. Studies predating the widespread use of fibre photometry found the steady-state DA concentration in the extrasynaptic space to be temporally stable and spatially heterogeneous, in the range of 10-30nM \citep{venton2003real}. This steady state depends on firing rate of DA neurons and on DAT activity \citep{gonon1985regulation}, factors which govern DA release and reuptake, respectively. Steady state DA in the extrasynaptic space exists despite rapid reuptake by DATs because of the extensively overlapping DA axonal arbors \citep{matsuda2009single} and the very high density of DA release sites. Thus, baseline DA at any time instant largely results from a dynamic equilibrium between release and reuptake, although other factors such as degradation as well as binding and unbinding to DA receptors are also involved.
        
DA impacts its efferent striatal targets primarily by acting on D1 DA receptors and D2 DA receptors of SPNs. As discussed in Sec.~\ref{sec:DA pathways}, distinct subgroups of SPNs in the striatum primarily express either D1 receptors (dSPNs) or D2 receptors (iSPNs). Activation of D1 receptors increases excitability and facilitates long-term potentiation (LTP), whilst activation of D2 receptors decreases excitability and promotes long-term depression (LTD), at the glutamatergic corticostriatal synapses. Plastic changes facilitated by DA in this manner are often modelled using a three-factor spike-timing-dependent-plasticity (STDP) rule \citep{gurney2015new, vich2020corticostriatal}, as STDP has long been known to be present in SPNs \citep{fino2010spike}. It should also be noted that acetylcholine is also thought to play a role in plasticity, with evidence to support the idea that pauses in the firing of striatal cholinergic interneurons are necessary for the induction of LTP and LTD \citep{reynolds2022coincidence}.

Aside from D1 and D2 receptors of striatal neurons, D2 receptors are also present on the glutamatergic cortical neurons which act to dampen striatal excitation \citep{bamford2004dopamine}. Furthermore, there exist autoreceptors of the DA neuron itself, which modulate DA synthesis, release, reuptake, and intrinsic excitability of the DA neurons themselves \citep{grace1995tonic}. These autoreceptors are present both at somatodendritic and axonal sites, including at the axon terminals. At the axonal sites, by activating voltage-gated potassium channels and possibly also by inhibiting calcium entry through voltage-gated calcium channels, autoreceptors inhibit the probability of DA vesicle release. At the synaptic sites, they also increase the rate of DA reuptake by enhancing DAT expression and activity. Long-term activation of DA autoreceptors leads to a reduction in the PKA-mediated phosphorylation of tyrosine hydroxylase, which in turn leads to decreased synthesis and vesicle packaging of DA. In the somatodendritic area, autoreceptors inhibit the excitability of the DA neurons by activating hyperpolarising potassium currents \citep{ford2014role}.

D1 and D2 receptors have different affinities to dopamine, as indicated by their relative dissociation constants \citep{richfield1989anatomical}. D2 receptors have a high affinity (low dissociation constant), meaning DA binds readily to them even at relatively low concentrations. D1 receptors have a comparatively low affinity (high dissociation constant), thus requiring higher concentrations of DA to receive the same level of receptor occupancy. For this reason it has been traditionally held that D1 receptors primarily response to phasic DA activity, whilst D2 receptors respond to primarily to tonic changes.

Indeed, the canonical tonic-phasic model of DA \citep{grace1995tonic} relies on this account of differences in receptor affinities. In this model, as a result of burst firing, DA neurons produce a phasic release of DA into the proximity of corticostriatal synapses, where it stimulates DA receptors of the striatal neurons to modulate plasticity. The majority of this DA is rapidly taken back up into the terminal by DATs, although it is suggested that some residual amount may persist in the extracellular space due to temporary saturation of DAT levels. The low tonic baseline concentration of DA in the extrasynaptic space is also maintained by axonal release mechanisms of the DA neuron. Whilst the concentration of this tonic DA is too low to affect D1 receptors of the striatal neurons, it is sufficient to activate D2 receptors, including the highly sensitive D2 autoreceptors of the DA neurons that modulate synthesis, release, and reuptake. In this manner, ``tonic modulates phasic'', as it is capable of decreasing the amplitude of phasic DA release \citep{grace1995tonic}. That is, when tonic levels are higher, the magnitude of phasic release is lower, and vice-versa.
        
Whilst this model still holds weight in the general consensus, it has been called into question by a computational study of receptor kinetics that takes into account the not only the varying affinities of receptors but also their relative abundances \citep{hunger2020abundance}. In this study, it is argued that although D1 receptors have a much lower affinity than D2 receptors, they are present in much smaller quantities, and so are susceptible to changes in tonic DA levels. By the same reasoning, it is held that since D2 receptors are available in much larger quantities, they are still collectively able to respond to changes in phasic activity, since tonic DA alone would not cause complete saturation. In this manner, it is concluded that the difference in the response of D1 and D2 receptors to tonic and phasic DA release is much smaller than previously believed; that is, tonic and phasic DA affect both receptor types \citep{hunger2020abundance}.

Early studies proposed DA transmission to be a global modulatory signal, affecting all areas of striatum indiscriminately \citep{schultz1998predictive}. Supporting this view is a recent experimental study which found only approximately 20\% of DA terminals to be in close proximity to dendritic domains \citep{ducrot2021dopaminergic}, suggesting that the remainder can either synapse independently to SPNs or release DA directly into the extrasynaptic space, allowing for volume transmission that affects many SPNs simultaneously. Further aligning with the idea of a global DA signal is the observation that striatal DA receptors are predominantly extrasynaptic \citep{sesack2010cortico}, and the suggestion from quantitative analyses that all neurons in the striatum may be within one micron of a DA synapse \citep{moss2008dopaminergic}.

Technological innovations -- in particular, the development of fast-scan cyclic voltammetry and fibre photometry -- have led to observations that call the view of a global, homogeneous DA signal into question. The greater temporal resolution afforded by these methods has allowed for recording of changes in DA concentrations on the scale of milliseconds, as opposed to the resolution of minutes afforded by earlier methods. Developments in calcium imaging, which can be utilised to measure a correlate of DA neuron activity, have also greatly enhanced the spatial extent of recording from 10s to 100s of micrometers up to several millimetres of striatum. These improvements in experimental methods have led to the findings that DA travels in waves between DLS and DMS \citep{hamid2021wave}, that dopaminergic responses to reward act on different timescales across DLS, DMS, and VS \citep{mohebi2024dopamine}, and that  ramping patterns arise within the DA signal \citep{hamid2016mesolimbic}. Thus, there appears to be an emerging view that contrary to earlier beliefs, the dynamics of DA may in fact be much more spatio-temporally nuanced than previously believed, and localised at the very least between the different functional areas of striatum.

\section{The role of dopamine in decision-making}
    \label{sec:the role of dopamine in decision-making}
    \begin{figure*}[t]
        \centering
        \includegraphics[width=19cm]{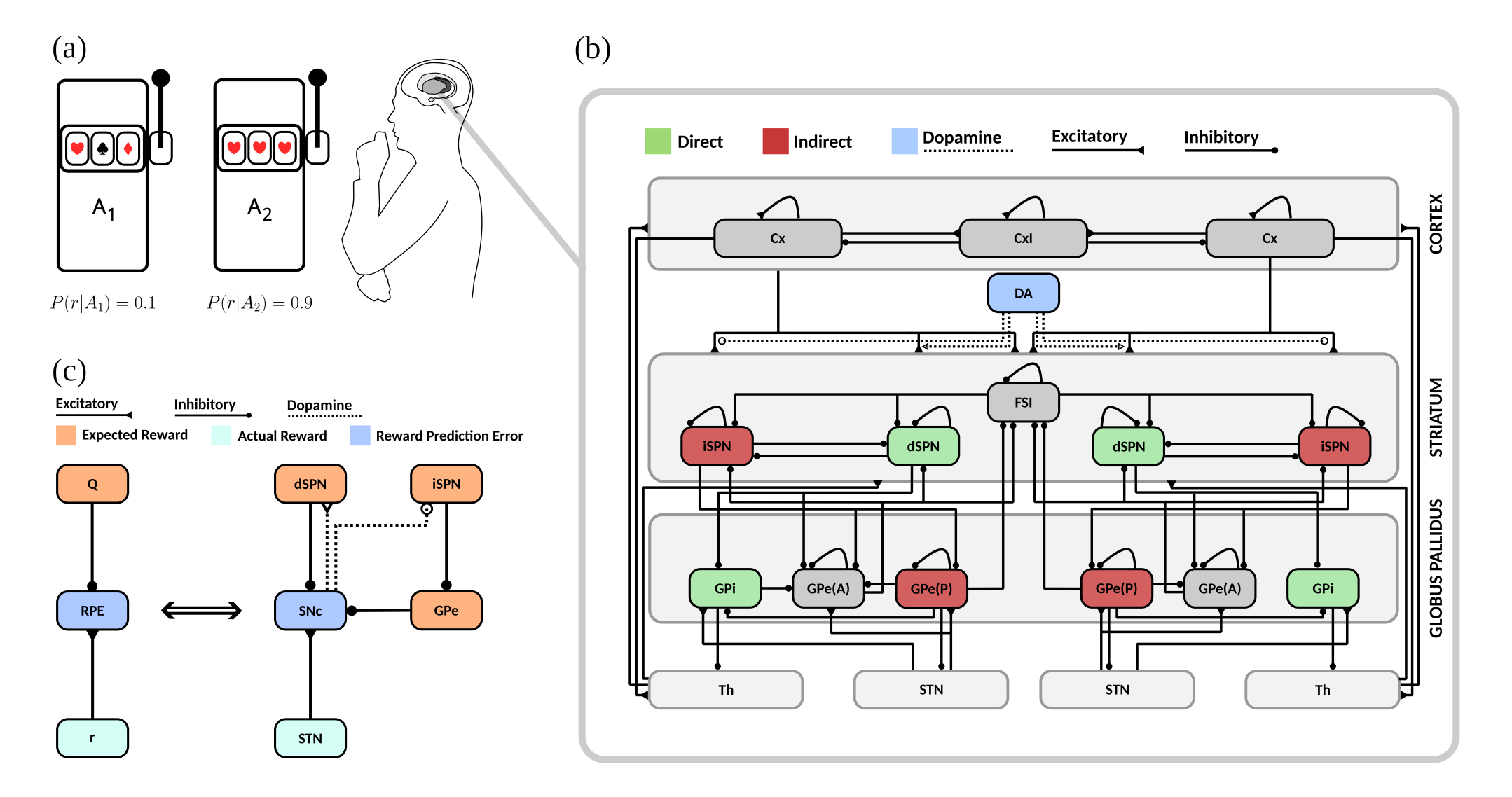}
        \caption{Task options map to cortico-basal ganglia-thalamic (CBGT) action channels. (a) Example two-armed bandit task, in which two actions $A_1, A_2$ are available, each with a different probability of reward, $P(r|A_1), P(r|A_2)$. (b) Schematic representation of the CBGT pathways with two action channels represented. Cx: excitatory cortical neurons, CxI: inhibitory cortical neurons, FSI: fast-spiking interneurons, dSPN: direct pathway spiny projection neurons, iSPN: indirect pathway spiny projection neurons, GPi: globus pallidus interna, GPe(A): globus pallidus externa (arkypallidal neurons), GPe(P): globus pallidus externa (prototypical neurons), STN: subthalamic nucleus, Th: thalamus. Direct pathway: Cx sends excitatory inputs to the dSPN population which in turn inhibits the GPi, leading to a net disinhibition of Th. Indirect pathway: Cx sends excitatory inputs to the iSPN population which inhibits the GPe which leads to disinhibition of the GPi and thus net inhibition of the thalamus. (c)  Proposed circuitry by which RPE may be encoded in SNc; STN delivers actual reward signal by excitatory inputs to SNc, the difference between dSPN and iSPN activity integrated over time encodes expected reward, the net activity in SNc activity thus reflects RPE.}
        \label{fig:cbgtbandit}
    \end{figure*}
    
    Decision-making in vertebrates is believed to involve processes within the canonical cortico-basal ganglia thalamic (CBGT) pathways, of which DA is considered the key component in reinforcing actions with positive outcomes \citep{schultz1997neural, schultz1998predictive} and deterring those that are aversive \citep{matsumoto2016midbrain, brombergMartin2010dopamine, tsutsui2025dopamine}. Aside from this role in reinforcement learning, DA is also thought to contribute to other behavioural aspects of decision-making, such as encoding value, motivation, and urgency. In this section, we introduce the CBGT pathways and the experimental paradigm of the forced n-choice task. Within this context, we will discuss the proposed functions of tonic and phasic DA in the decision-making processes.
    
    \subsection{Decision-making pathways of the basal ganglia}
        \label{sec: decision-making}
The canonical model of the CBGT circuit \citep{alexander1986parallel, albin1989functional} (see Fig.~\ref{fig:cbgtbandit} (b)) posits that computation is regulated by two parallel pathways, the direct and indirect pathway, which as a convention (since there are several loops) we consider to originate with cortical inputs to the striatum. In the direct pathway, the D1-expressing dSPNs (see Sec.~\ref{sec:electrophysiology}) project to the SNr and GPi, which in turn project to the thalamus \citep{albin1989functional} (although not exclusively -- see Sec. ~\ref{fig:DApaths} for full discussion of connectivity). Since dSPN, SNr, and GPi neurons are primarily GABAergic, the net effect of direct pathway activation is disinhibition of the thalamus and an increase in thalamic firing rates \citep{mink2003basal}. The indirect pathway consists of D2R-expressing iSPNs that project to the GPe. The GPe sends inhibitory projections to the STN, which in turn inhibits the GPi. Thus, indirect pathway activation yields increased GPi activity and hence increased inhibition of the thalamus and a decrease in thalamic firing rates \citep{mink2003basal}.

Cortical representations of motor plans are thought to be routed to the dorsolateral striatum, and so the direct and indirect pathways are said to compete with one another for initiation or inhibition of the motor output, and as such they are often termed the ``Go'' and ``No-Go'' pathways, respectively \citep{frank2005dynamic, collins2014opponent, bogacz2017reinforcement}. In computational frameworks, it is supposed that for an action to be initiated, the direct pathway activity must exceed that of the indirect pathway to such an extent that the resulting excitation of the thalamus leads to crossing of a certain firing rate threshold, thereby initiating a cascade of activity downstream that permits motor plan execution and perhaps shapes its kinematics \citep{dunovan2016believer}.

DA neurons regulate excitability and plasticity in the striatum (see Sec.~\ref{sec:electrophysiology}) and send transient signals that reflect RPEs following action initiation or inaction \citep{schultz1998predictive}. Thus, when an action yields a positive outcome that surpasses expectations, the  strength of the corticostriatal synapses onto the direct pathway neurons involved in selection of the action is increased, and synapses onto the indirect pathway neurons are weakened. In this manner, DA plays a critical role in regulating the relative influences of the CBGT pathways.

In the context of decision-making, it has been proposed that several sets of direct and indirect CBGT pathways may exist as what are termed ``action channels'', each representing a possible motor action \citep{mink1996basal}. It is supposed that the competition between the direct and indirect pathways within each action channel shapes that channel's performance in a higher level competition among action channels for the initiation of their corresponding actions, in a so-called ``winner-takes-all'' framework \citep{gurney2001computational, collins2014opponent}. Although there is some empirical evidence to suggest that such action channels may exist in spatially compact neural clusters \citep{barbera2016spatially}, this explicit segregation is not an unconditional requirement for the concept, and we posit that it is plausible for action channels to be dynamically formed depending on specific sets of cortical inputs that arise.

It should be noted that, although we continue the tradition of adopting the notions of direct and indirect pathways here, this framework represents an abstraction used for convenience. The actual neuroanatomy is somewhat more complex, with the existence of an SPN subpopulation that co-express both D1 and D2 receptors \citep{bonnavion2024striatal}, the finding from studies of striatal chemical anatomy that only 10\% of SPNs project exclusively to GPe or SNr \citep{levesque2003novel}, and recurrent inhibitory interactions between D1 and D2 SPNs \citep{taverna2008recurrent}. Nevertheless, the pathway model still provides a useful platform for conceptualizing basal ganglia functions and the influences of DA, albeit with these caveats in mind.

    \subsection{Evaluating the reward environment}
        \label{sec:experimental frameworks}

It has been posited that one of the key goals of adaptive agents, necessary for survival, is to minimise surprise in sensory exchanges with the environment \citep{friston2010free}. In other words, the task is to minimise prediction errors -- the discrepancy between observations and expectations -- a task in which DA appears to be paramount to resolving. To provide a necessary contextual framework for describing how it does this, we introduce here the paradigm of the n-choice task or ``n-armed bandit'' task \cite{sutton1998reinforcement}, which is perhaps the most widely adopted framework for investigating decision-making and reinforcement learning.

Conceptually, we may think of this task as a choice between several levers on a machine, each of which delivers a reward, with either reward magnitudes or reward probabilities varying across levers (see Fig.~\ref{fig:cbgtbandit} (a)). Here we will consider principally the scenario of different reward probabilities. For instance, consider a 2-armed bandit task with the arms denoted $A_1$ and $A_2$. Suppose that an agent obtains a reward with probability $P(r|A_1) = 0.1$ when $A_1$ is selected and $P(r|A_2) = 0.9$ when $A_2$ is selected. The agent's task is to \textit{learn} which lever is optimal and which is suboptimal, to inform subsequent decision-making. The goal is often framed in terms of minimising regret, which is defined as the loss resulting from deviation from the globally optimal policy \citep{auer2002finite}. Practically, the agent's goal is to learn the expected value of each action and utilise these values to make rewarding decisions. As we will see, DA appears to play a key role in enabling learning of and providing updates to such values. Note that decisions are not solely based on these values; other factors such as uncertainty are also relevant, as will be discussed in the following subsection). The decision-making pathways of the basal ganglia appear to be well suited to resolve this task, as empirical data from experimental \textit{in vivo} studies \citep{schultz1997neural, samejima2005representation, hamid2016mesolimbic} and in-silico models \citep{vich2020corticostriatal, collins2014opponent, wang2024dopamine} have shown.

Considering this task in terms of the CBGT pathways, we may suppose that each choice is represented by an action channel corresponding to some motor action sequence that drives the agent to pull one lever or the other. When a decision is made, the chosen lever is pulled and a reward is either received or not. If a reward is received, it is supposed that phasic DA is delivered to the striatum, resulting in strengthening of eligible \citep{Shindou2019silent, shouval2025eligibility, rubin2021credit, fisher2017reinforcement, izhikevich2007solving} corticostriatal synapses onto dSPN neurons, presumably those in the selected action channel (see Section \ref{sec:phasic}), and weakening of those onto the channel's iSPN population, at a rate that depends on the amount of DA available for plasticity. The resulting effect is that the rewarded action will have a greater probability of being selected during the next trial, due to the change in firing of the reinforced SPN population.
        
Frameworks such as the n-choice task are also often conceptualised in terms of the explore-exploit dilemma \citep{chakroun2020dopaminergic, wilson2014humans, addicott2017primer, bergertal2014exploration}. After the agent has completed a few trials of the n-choice task, they may converge on a preferred, ``exploitative'' action -- the action with the highest value. Those alternative actions which carry a greater uncertainty in terms of value or probability of reward, we term ``exploratory'' actions. The agent faces a trade-off between the exploiting the action of known value or exploring the less certain options for a chance of greater reward (note that even when reward magnitudes are the same, an exploratory option may deliver greater phasic DA release due to the fact that phasic DA encodes reward prediction error rather than the actual reward, see Sec.~\ref{sec:phasic}).  

The explore-exploit dilemma can become more challenging to navigate when reward magnitudes vary along with reward probabilities; for instance, a predator may need to make the decision to hunt small, easily caught prey, for a modest reward with a high chance of success, or to hunt larger, more elusive prey, with a lower chance of success but significantly higher payoff. In addition to controlling what action it takes, an animal controls its reaction time.  Especially fast reaction times may compromise accuracy but offer the opportunity to explore many choices in a short time period.  Slow reaction times can enhance accuracy but can come with two types of costs: fewer opportunities for rewards within a given time window, and also the possibility that rewards may be lost, as when prey escapes before a predator goes after it. Thus, we have here a second dilemma, which is known as the speed-accuracy trade-off \citep{bogacz2010neural}. Aspects of the animal's physiological state such as hunger or thirst may induce urgency and modulate the reaction time and decisions made. Motivational states linked with cognition, such as a mother animal's drive to hunt, triggered by a desire to provide food for her offspring, may also impact reaction times. Urgency, motivation, resolution of the explore-exploit dilemma and the speed-accuracy trade-off are all posited to be heavily influenced by the DA signal, as will be discussed in the subsections that follow.

    \subsection{The role of phasic dopamine}
        \label{sec:phasic}
In the field of reinforcement learning, it is often posited that the sole purpose of decision-making is maximisation of a reward signal \citep{sutton1998reinforcement}. When we observe the behaviour of animals in the face of this goal however, their decisions may appear suboptimal, if not completely irrational. Primate studies, for example, have shown that given a choice between a certain option yielding a consistent reward and an uncertain option yielding a reward of the same magnitude but with lower probability \citep{fiorillo2003discrete} or a reward with the same probability but of varying magnitude (the same expectation value) \citep{rosati2012decision}, the subjects often demonstrate a tendency towards the more uncertain option. In vertebrates, behaviour such as this may be explained by the notion that the RPE, not the absolute reward itself, ultimately modulates the decision policy \citep{rescorla1972theory, schultz1997neural}.

To aide the discussion in this section and those that follow, we will briefly introduce and utilise some formalisms from reinforcement learning (for a more complete introduction, see \citep{sutton1998reinforcement}). Making accurate decisions in order to maximise reward rate is dependent on having accurate expectation values for each of the choices available. Given that in most experimental and natural paradigms, the consistency or magnitude of reward output from actions is non-stationary, the agent must have a useful way to update the expected reward value of each action. A common means to achieve this is through a special case of temporal difference (TD) learning -- an algorithm known as Q-learning \citep{watkins1992q}, represented by the update rule
        \begin{equation} \label{eq:Q}
        \begin{array}{rl}
            Q(S_{t+1}, A_t) & = \; \; Q(S_t,A_t) \\
            + & \! \! \alpha \left[ (R_{t+1} - Q(S_t, A_t)) + \gamma \max_a Q(S_{t+1}, a)  \right].
            \end{array}
        \end{equation}
        implemented when reward $R_{t+1}$ is received at time $t+1$ after taking the specific action $A_t$ at time $t$.

Here, $Q(S_t, A_t)$ represents the expected value for taking an action $A$ whilst in a state $S$ at a time $t$.  The term $\alpha$ represents the learning rate and $\gamma \max_a Q(S_{t+1}, a)$ denotes the estimate of the optimal future return available from the state $S_{t+1}$, reduced by the discounting factor $\gamma \in [0,1]$. Let us for now ignore then latter term (we will come back to it in our discussion of DA ramping). With $\gamma = 0$ in equation (\ref{eq:Q}), 
        
        value updates are driven entirely by the reward prediction error, defined as $R_{t+1} - Q(S_t, A_t)$. 
    
Measurements of the DA signal during learning in paradigms such as the n-choice task show that the amplitude of phasic DA evolves according to such a rule \citep{morris2006midbrain}, with larger spikes appearing for more unexpected, exploratory actions (higher RPE) and diminishing in amplitude when an action is continuously exploited (decreasing RPE). Thus, in this manner the DA system rewards uncertainty reduction:  the synaptic weights of the SPNs corresponding to the chosen action are updated relative to the amount of uncertainty, with larger increases in dSPN weights when more unexpected rewards occur. 

There is a discrepancy between this model and the biological reality, however. Whilst both positive and negative RPEs have been observed in the phasic DA signal, positive RPEs are more frequently observed and are greater in magnitude \citep{krausz2023dual}.

        Native to all reinforcement learning models is the problem of \textit{credit assignment}. That is, how should credit for success or blame for failures of an action be distributed amongst the components which were involved in the decision-making process \citep{sutton1998reinforcement}? In the context of the biological model of reinforcement at hand, we must ask; given that \textit{phasic} firing of DA neurons during reward events involves synchronised population activity and a supposed global signal (see Sec ~\ref{sec:electrophysiology}), how can the credit assignment problem be resolved? That is, if we make the assumption that competing populations of SPN neurons encode different motor actions that are reinforced by reward, how is the phasic DA signal reflecting RPE constrained to only affect those SPNs that were involved in the rewarding action? To our knowledge, two possible answers to this question, which may not necessarily be mutually exclusive, have been proposed.

        Firstly, there is the suggestion that after an action is executed, there is a period of sustained activity in the population of cortical neurons that were involved in selecting the action \citep{cisek2007cortical}. This sustained activity would carry over into the cortical neurons' striatal targets, ensuring that these ensembles of cortical and striatal neurons would satisfy the conditions of a three-factor STDP rule when a DA surge subsequently arrived, whereas those neurons without sustained activity would be much less likely to do so. Thus, the phasic DA would only induce plastic changes in the corticostriatal synapses corresponding to the action channel relevant to the selected action. This mechanism has been implemented successfully in a CBGT computational model \citep{rubin2021credit, clapp2024cbgtpy}. 
        
        Secondly, some studies suggest that pauses in the firing of cholinergic interneurons (CINs) combined with phasic DA activity are required for long term potentiation (LTP) of corticostriatal synapses to occur \citep{reynolds2022coincidence}. Thus it is suggested that such pauses in activity may be localised to the population of neurons whose plastic weights are to be modified, and the lack of pauses elsewhere would ensure that plastic changes do not occur where unintended even when a global DA signal arises. Finally, we suggest that it is quite possible that both of these mechanisms may be used in parallel to resolve the problem of credit assignment.

        The notion that phasic DA encodes RPE has been the central dogma ever since the seminal work by Schultz, Dayan, and Montague at the turn of the 21st century \citep{schultz1997neural}. 

        Since then, several hypotheses have been proposed as to the neural mechanism by which the RPE and its components -- reward and expected reward -- are encoded \citep{brown1999basal, tan2008local, hazy2010neural, vitay2014timing, mikhael2016learning}, but experimental evidence has only been provided relatively recently to support such hypotheses \citep{eshel2015arithmetic, tian2015habenula, tian2016distributed, watabe2017neural}, which are still inconclusive.
        
        In \citep{mikhael2016learning}, it was suggested that the expected reward for a given action is encoded in the difference between the corticostriatal synaptic weights of the dSPN and iSPN populations, whilst the sum of those weights represents the uncertainty about that value \citep{mikhael2016learning, vich2020corticostriatal}. Though this model proves to be computationally effective and robust, to the best of our knowledge it remains to be experimentally verified. On the other hand, in \citep{tian2016distributed}, it was shown that the reward and expected reward components of the RPE signal in VTA may be distributed across the striatum, ventral pallidum, lateral hypothalamus, and STN. Another experimental study has suggested that both expected reward and actual reward are encoded in the PPN \citep{leblond2014role}; however, this idea conflicts with more recent work that found only the actual reward to be encoded \citep{skvortsova2021causal}. 
        
        As for the RPE calculation, one experimental study \citep{eshel2015arithmetic} has provided evidence that GABA neurons of the VTA act to inhibit the DAergic neurons in that nuclei, providing a source of subtraction and causally contributing to the RPE calculation. Nevertheless, an empirically-backed network-level explanation of how the expected reward and uncertainty values are incorporated with the actual reward to control the activity level of SNc or VTA DA neurons remains unclear. 

        We propose a potential solution for this problem in dorsal striatum. SPN firing rates are highly correlated with their corticostriatal synaptic weights. The dSPN population directly inhibits the SNc. The iSPN population inhibits the GPe, which in turn sends inhibitory GABA inputs to the SNc, and thus the net effect of the iSPN activity may be disinhibition of the SNc. Taking the assumption then that the reward expectation is encoded in the relative balance of dSPN to iSPN activity, combined with a reward signal that could plausibly derive from the STN (a population known to innervate the SNc \citep{guillaumin2021experimental, hamani2004subthalamic} and also receiving direct glutamatergic input from PPN \citep{bevan1995cholinergic}), the resulting population activities may encode RPEs (see Fig.~\ref{fig:cbgtbandit} (c) for a schematic representation). That is, when there is a low reward expectation and high actual reward, there is low inhibition (from dSPNs) and high excitation (from iSPNs, STN) to SNc, yielding an increase in activity. As per \citep{eshel2015arithmetic}, there is empirical evidence to support the plausibility of such a subtractive calculation. As the reward becomes more expected, the level of inhibition (dSPN activity) to SNc increases and since excitation is also high, the result is little change in baseline SNc activity. Although connections between these populations have been empirically observed (as detailed in Sec.~\ref{sec:DA pathways}), this explanation is speculative, although the idea could be investigated with simultaneous recording of the aforementioned populations across trials where action-reward contingencies are being learned.

        Note that this proposed mechanism of RPE encoding necessitates that SPN populations are involved in both action selection and delivering the expected reward value to the SNc. Given that the majority of SPNs synapse to multiple sites \citep{levesque2003novel}, and the manner in which expected reward is proposed to be encoded between the difference the dSPN and iSPN corticostriatal synaptic weights \citep{mikhael2016learning} and integrated over time via the firing rates of the respective neurons, this does not seem implausible. Another caveat which may be raised is that the signal from iSPN to SNc via GPe may not be fast enough to be considered for inclusion in the RPE signal which typically arrives very promptly following action selection or receipt of reward. However, the notion that the expected reward value is integrated over time in the firing rates of the SPNs during the time-course of the decision, resolves this issue. Such a mechanism could also explain the emergence of the ramping signal in DA neurons, as will be discussed in Sec. ~\ref{sec: search for the origins of ramping}.
        
        It has been shown that in addition to generating a response to tangible rewards such as food or money, phasic DA activity associated with RPE is also generated for those rewards which are non-tangible. In particular, it has been shown that the same reward circuitry for monetary rewards is recruited in response to positive social behaviour, promoting the idea of DA as a ``common neural currency'' for rewards \citep{izuma2008processing, wake2017common}. Beyond reward, phasic DA has been shown to reflect other kinds of prediction errors in different parts of the striatum, such as action prediction errors \citep{greenstreet2025dopaminergic} and sensory prediction errors \citep{takahashi2017dopamine}, as will be discussed in Sec.~\ref{sec: instratriatal integration}.

        The burst firing of DA neurons and subsequent release of DA which leads to SPN DA receptor occupation, may facilitate reinforcement or depression of the targeted corticostriatal synapse, depending on the DA receptor subtype. However, it has been shown in computational models of receptor kinetics \citep{dreyer2010tonic, hunger2020abundance} that when short bursts are followed by a pause in DA neuron action potentials, the opposite occurs; that is, burst-pause DA neuron firing patterns lead to effective unbinding of DA receptors on target neurons. Thus, when DA cells pre-emptively respond to a potentially rewarding event that turns out to be unfavourable or absent, it is hypothesised that they may adjust course by producing a subsequent pause signal and hence avoiding promotion of the non-rewarding action.
        
        Overall, although some theoretical progress has been made with the aid of computational models, the fundamental question of how RPE is computed and transmitted to the DA hubs that signal to the striatum remains unsolved, and experimental studies will be required to help elucidate this problem. Furthermore, in addition to their role in reinforcement learning, there is evidence that phasic DA signals also modulate aversion and avoidance \citep{greenstreet2025dopaminergic, stephenson2019pallidal, gentry2016phasic} as well as sensory events and movement \citep{bakhurin2025dopamine, engelhard2019specialized}; however, in-depth discussion of these points are beyond the scope of this review.
        
    \subsection{The role of tonic dopamine}
        \label{sec:tonic}
        Whilst the role of DA burst-firing in decision-making processes is at least to some extent clear in that it encodes RPE, the function of the tonic DA level is more ambiguous and often disputed. Variations in the tonic level of DA have been posited to encode motivation \citep{niv2007cost}. Given the ambiguity of this term, however, it is instructive first to provide a clear definition.

        At the time of its conception in behavioural neuroscience, the notion of motivation was generally used to refer to homeostatic drive \citep{lorenz1973motivation, berridge2004motivation}. In other words, motivation was thought of as the drive to maintain a physiological homeostatic state. For instance, a hungry individual may be motivated to search for food in order to no longer be hungry -- to restore appetite to a homeostatic baseline. Although motivation under this definition is still occasionally used, it has largely been replaced by the more modern concept of incentive salience \citep{berridge2004motivation, berridge2007debate, berridge2025incentive}.

        Incentive salience is the motivational incentive value or ``wanting'' (as opposed to ``liking'', which is the hedonic impact of the reward itself) of a reward or an associated conditioned stimulus \citep{berridge2004motivation}. One of the key distinctions from the homeostatic drive theory of motivation is that incentive salience may exist independent of physiological state. For instance, one may be motivated to eat another piece of chocolate, despite being fully satiated. It is also important to appreciate that ``liking'' and ``wanting'' normally go hand-in-hand, but may operate independently of each other and are thought to be operated by separate mechanisms. Indeed, ``liking'' and ``wanting'' were originally thought to be encoded by phasic and tonic DA, respectively. However, a direct causal role for DA in the sensation of pleasure has largely fallen out of the consensus view, since studies have shown suppression of DA inhibits subjective wanting but not the hedonic liking of reward \citep{brauer1997high, berridge2025incentive}. We refer the reader to \citep{berridge2004motivation} for a full review of these motivational concepts from a behavioural neuroscience perspective.

        Regardless of one's definition of motivation's proximal causal mechanism, the functional description of what motivation does, can be relatively uncontroversially described in terms of two components; (i) direction of behaviour in pursuit of goals, and (ii) vigour of habitual actions \citep{niv2006normative}. 

        The manner in which tonic DA may reflect both of these functional aspects of motivation may be understood through its purported role as the inverse temperature parameter in the so-called softmax decision policy (a function used for action selection in reinforcement learning models). A typical formulation of such a model is given by a Boltzmann selection equation,
        \begin{equation} \label{eq:softmax}
            P(S_t,A_t) = \frac{\exp (\beta Q(S_t, A_t))}{\sum^n_{i=1}\exp(\beta Q(S_t, A_i))},
        \end{equation}
        where, as in equation (\ref{eq:Q}),  $Q(S_t,A_t)$ represents the expected reward from taking an action $A_t$ in state $S_t$ at time $t$, $P(S_t,A_t)$ denotes the probability of selecting that action, and $\beta$ represents the inverse temperature. Essentially, the inverse temperature may be thought of as modulating the extent to which the pre-existing preference towards one action over the others impacts decisions. Thus if tonic DA levels are low (low $\beta$), the effect of the preference is considered to be low, and actions have relatively similar likelihoods such that the agent has a greater tendency towards exploration. Conversely, if the tonic DA levels are high (high $\beta$), then the sensitivity to differences in the Q-values is emphasised and the agent has a greater tendency towards exploitation \citep{beeler2010tonic}. It should also be noted that norepinephrine (of which DA is a precursor) has also been posited as encoding inverse temperature \citep{doya2002metalearning}. Of course, it may be that both neurotransmitters contribute.  

        Whereas phasic DA is thought to affect synaptic plasticity of SPNs, tonic DA is postulated to affect their excitability \citep{grace2007regulation}. This modulation of excitability is a plausible biological explanation of how tonic DA modulates choice preference as in the aforementioned phenomenological model whereby tonic DA represents inverse temperature. Thus, up to a certain point, in a non-saturated regime, higher tonic DA increases excitability (thus invigorating habitual actions) and increases discrimination between choices, lower tonic DA decreases excitability and decreases choice discrimination. However, if tonic DA levels surpass a certain level (very high excitability), then there may be a regime change such that the effect is to distort any discrimination between the options due to saturation. That is, if we consider the firing of SPNs as a first passage process where the threshold is a firing rate that will lead to the cascade of activity that engages the ``Go'' or ``No-Go'' pathway as described in Sec.~\ref{sec: decision-making}, then the impact of tonic DA is to effectively raise (low tonic DA, lower excitability) or lower (high tonic DA, higher excitability) that threshold. In this manner, tonic DA may direct action selection towards habitual or more uncertain actions, in line with its purported function in directing goal-directed behaviour.
        
        If tonic DA is responsible for modulating the balance between exploration and exploitation, then the extent of its impact may well be an evolutionary trait, since the optimal degree to which an animal ought to base future behaviour on past experience varies across environments and dietary habits of the organism, as noted in \citep{beeler2010tonic}. For instance, in the resource-scarce environment of the snow leopard, it may be suboptimal to exploit the same exact hunting ground consistently and better to continually explore the available terrain to seek out the scarce prey. On the other hand, for bovines and other ungulates, it may be more advantageous to favour exploitation of a known grazing patch rather than continuously expending energy to find new foraging ground.
        
        We must note however that while the manner in which tonic DA has been proposed to modulate the explore-exploit trade-off is biologically grounded, there is a certain ambiguity as to the direction of causality. It has been argued \citep{berke2018dopamine} that the evidence for changes in a tonic baseline of extracellular DA that can be clearly distinguished from phasic activity is actually sparse. While it may well be the case that tonic firing and release of DA from DA neurons increases as some function of motivation, it is also possible that the rise in tonic DA levels is mostly driven by diffusion of DA resulting from spillover (see Sec.~\ref{sec:electrophysiology}) following periods of high phasic activity and temporary saturation of DATs. Thus, it remains unclear whether (a) tonic DA as a reflection of motivation causes an increase in exploitation, or (b) exploitation and associated DA bursts cause an increase in tonic DA. 

\begin{figure}
            \centering
            \includegraphics[width=1\linewidth]{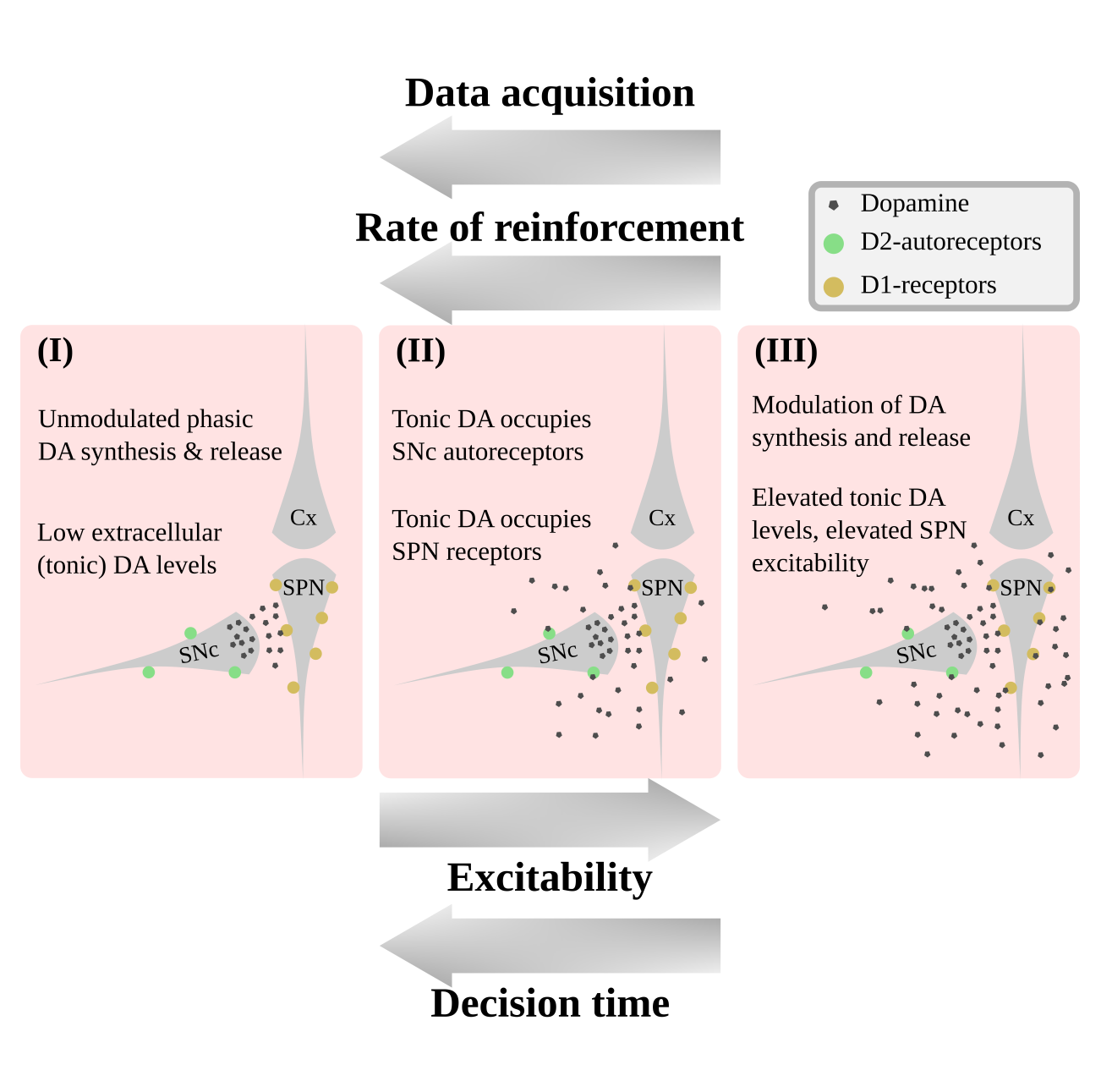}
            \caption{Proposed DAergic modulation of the speed-accuracy trade-off. (I) Initially the tonic DA level is low and there is no net increase in phasic DA suppression or SPN excitability. (II) As rewards events occur, the level of tonic DA increases incrementally due to residual DA left over from phasic activity. This effectively enhances excitability of SPNs and reduces the amount of dopamine released during burst firing of the DA neuron. (III) As a result of tonic DA levels rising, decision times become faster and the rate of reinforcement decreases.}
            \label{fig:sat}
        \end{figure}

        We propose here a hypothesis that resolves this problem. Without inferring any behavioural functions, we can state objectively that tonic DA affects decision-making by at least two mechanisms: firstly, it acts on the synthesis and release-modulating D2 autoreceptors of the DA neuron, dampening the amplitude of phasic DA transients and effectively reducing the magnitude of plastic reinforcements; secondly, it acts on DA receptors of the SPNs to cause a net increase in excitation of dSPNs and a decrease in that of iSPNs. Following the canonical model of the CBGT pathways, tonic DA in this manner may effectively decrease decision time, since the time to reach a thalamic firing rate threshold will be diminished due to the asymmetric pressure on the direct and indirect pathways. In noiseless environments, where an agent has a high level of certainty over the outcome of their actions, it is often optimal to decrease decision time in order to exploit the actions as much as possible within a given time window. On the other hand, in a noisy environment, where the outcome of actions is uncertain or volatile, it pays to deliberate for longer in order to accumulate more evidence and thus increase the accuracy decisions (see Fig. ~\ref{fig:sat}). Thus, we hypothesise that tonic DA plays a crucial homeostatic role in resolving the speed-accuracy trade-off. 
        
This idea is probably better understood through an example. Suppose an agent begins in a noise-free environment and is able to exploit their actions for reward repeatedly. According to the mechanisms of the tonic-phasic model, this will lead to a decrease in decision time, causing the agent to exploit the action more frequently, as optimality demands. Simultaneously however, the rate of reinforcement of the exploitative action will decrease, due to the action of tonic DA on the autoreceptors. This may be beneficial to the agent to prevent over-learning of an action (to prevent a fixation when outcomes of the action change) and maintain adaptability in a changing environment. It also aligns with theory of the phenomena of satiety \citep{berridge2004motivation, berridge2007debate}. 

        In this proposed framework then, the direction of causality between motivation, exploitation, and tonic DA levels is circular. In the simplest terms, an action is rewarded, which leads to reinforcement of the action and an increase in the level of tonic DA. The higher level of tonic DA provides a decrease in decision times (which may plausibly be interpreted as an increase in motivation) and also a bias towards the reinforced action which is again exploited.
        
\section{The phenomenon of dopamine ramping}
    \label{sec:ramping}
    The phenomenon of DA ramping refers to gradual increases (or decreases) in the extracellular DA concentration across occuring on timescales ranging from a few seconds \citep{jakob2022dopamine} to several minutes \citep{hamid2016mesolimbic}. Ramping in the DA signal has been brought into the spotlight by several studies over the past decade or so \citep{howe2013prolonged, hamid2016mesolimbic, mohebi2024dopamine}, enabled by the increase in temporal resolution afforded by modern recording techniques, such as fibre photometry and fast-scan cyclic voltammetry. The lower resolution of traditional techniques, like microdialysis techniques, revealed only a baseline (tonic) level of DA and distinct phasic transients correlated to RPE. Ramps, in contrast, reflect more gradual, temporally extended changes over a range of DA concentrations, which have been observed across the striatum \citep{howe2013prolonged, mohebi2024dopamine}.
    
    \subsection{A search for the origins of DA ramping}
        \label{sec: search for the origins of ramping}
        As discussed in Sec.~\ref{sec:neuroanatomy}, tonic and phasic DA operate via distinct neural mechanisms. Tonic DA reflects a gradual release of DA over time via axonal varicosities of the DA neuron, whereas phasic DA stems from the rapid release of DA from the terminal in response to burst firing of the DA neuron. A starting point in understanding the relation of ramping in the DA signal to the tonic and phasic components is therefore to ask how the ramping aspect is generated. Does it arise from tonic-like release, phasic transients, both, or some other mechanism? 

        There is evidence to suggest that ramping occurs from tonic-like mechanisms. In \citep{howe2013prolonged}, the electrochemical profile (changes in voltage and current measured with fast-scan cyclic voltammetry) of DA in the ramping signal was found to match that of DA release evoked by tonic electrical stimulation \textit{in vivo}. Furthermore, in a recent study \citep{mohebi2019dissociable}, it was concluded that in contrast to the VTA DA cell firing and DA release that reflect RPE, extracellular DA fluctuations in the NAc that reflect motivation arise from local, non-spiking mechanisms. Indeed a later study by the same group \citep{mohebi2023accumbens} suggested that ramps in cholinergic interneurons (CIN) can account for DA release ramps in the absence of changes in firing of the DA neurons. This idea is supported by experimental evidence showing that CINs can promote local DA release via nicotinic acetylcholine receptors expressed on nigrostriatal axons, independent of action potentials in the soma \citep{threlfell2012striatal}. The proximal causal mechanism of such CIN activity is an active area of investigation, but one recent study has suggested that DA itself may be involved in a reaction diffusion mechanism with CINs, given that DA acts to inhibit activity of CINs via their D2 receptors \citep{matityahu2023acetylcholine}.
        
        In contrast with this evidence for tonic release mechanisms, another study \citep{kim2020unified} has reported ramping in the firing patterns of VTA cell bodies that may suffice to explain the ramping detected in fibre photometry signals. In further support of this view, a calcium imaging study found ramping between cue onset and self-timed movement in SNc DA neuron axon terminals, VTA DA neuron cell bodies, and extracellular striatal DA release  \citep{hamilos2021slowly}. 

        In Sec. ~\ref{sec:phasic}, we proposed a mechanism by which inhibition of SNc neurons by dSPNs, net disinhibition of SNc neurons by iSPNs via GPe, and excitation of SNc neurons via STN may encode RPE. We suggested that if the expected reward value of actions is indeed encoded in the difference between dSPN and iSPN weights (as proposed in \citep{mikhael2016learning}), then it is plausible that via the aforementioned pathways, the expected reward value transferred to SNc may be integrated over time. Given that ramping activity has been observed in SPN populations in the lead-up to an action, it is thus possible that such ramping observed in SNc neurons may be effectively induced by SPN activity.
        
        Of course, the findings and hypotheses described here need not be mutually exclusive. It is plausible that ramping of extracellular DA may be generated by more than one mechanism. What remains to be identified however, both in the case of CIN-evoked ramping and ramping resulting from DA neuron firing, is the underlying origin of the effect. Thus an important line of investigation lies in the development of complete circuit models, which may help elucidate how ramping-related phenomena emerge. 
        
    \subsection{The role of ramping}
        As we have argued throughout this work, before making any inferences about the role of DA in decision-making behaviour, it is important to first examine its mechanistic effects on other neurons. Phasic DA transients, with their short duration and high magnitude, affect corticostriatal plasticity and D1-SPN excitability. Tonic DA, with its low but persistent concentration, affects primarily D2-SPN but also D1-SPN excitability. What affect, then, does ramping have on SPNs? Ramping occurs across the full range of observed DA concentrations and, depending on how it is defined, may exist on a timescale ranging from a few seconds to a few minutes. Given its variable nature, it seems likely that ramping is mostly involved in modulating SPN excitability, although it may also have the capacity to affect plasticity.
    
        Historically, one of the earliest functional associations of the substantia nigra and DA has been its effect on movement, in particular its role in movement dysfunction in Parkinson's disease, as detailed in \citep{fahn2008history, goetz2011history}. Hence, before making any behavioural inferences, which are often dependent on complex theories involving multiple assumptions, it is perhaps most instructive to consider a simpler explanation of how DA ramping may be involved in the control of basic motor actions.

        A recent experimental study investigated ramping in head-fixed mice involved in self-timed movement tasks in which the mice were trained to make a lick (movement) after a self-timed interval following a start-timing cue \citep{hamilos2021slowly}. The animals only received a juice reward if they waited for a predetermined interval before making the first lick. DA ramps that occurred during the timing interval were strong predictors of trial-wise movement timing; steeper ramps were associated with earlier trial initiation (first licks), shallower ramps were associated with later trial initiation. The ramping was thus potentially related to the animal's increasing expectation of reward delivery in response to eventual movement. That is, the authors suggest that the DA ramps may modulate or reflect the instantaneous probability that a reward-related movement is imminent. 
        
        This suggestion aligns with one of the hypotheses proposed in an earlier theoretical work \citep{lloyd2015tamping}, which speculated that ramping may be involved in signalling the latency with which actions would be performed in a semi-Markov decision process, where each state transition has probabilistic rather than fixed timing. So rather than solely choosing an action, each decision also selects the latency with which to perform it. Incorporating such latency into a DA response function, the authors' modelling produced a signal that aligned closely with ramping observed in empirical data.
        
        Thus far we have considered the impact of DA on learning almost exclusively in the context of bandit tasks that, in the terminology of reinforcement learning, are considered to be \textit{myopic}. That is, models of such tasks focus on updates based on immediate rewards without accounting for future states or delayed consequences, assuming a single state and a discount factor $\gamma = 0$ (see Sec.~\ref{sec:phasic}). However, such tasks do not include behaviour directed toward distant goals, which may require sustained drive that goes beyond what discrete transient (phasic) signals can provide \citep{howe2013prolonged}. Thus, in investigating the role of ramping in the DA signal, we must consider beyond a myopic TD(0) framework (with $\gamma = 0$) towards temporally extended state representations, as in TD(0) with $\gamma > 0$, or TD($\lambda$) -- an episodic formulation of sequential states -- where the expected future reward increases gradually as the agent progresses through a sequence of states towards the goal.
        
        In one of the earliest observations that detected DA ramping (in both DS and VS) with the use of fast-scan cyclic voltammetry in rats engaged in maze navigation, it was suggested that the level of DA increase in ramping scaled with the distance to and size of anticipated rewards, suggesting that such prolonged signalling could reflect motivational drive \citep{howe2013prolonged}. Rats were required to run through mazes of different configurations, varying in length and in rewards that were available at different goal regions. It was found that in all maze types, the DA ramping became strongly biased towards the goal with higher rewards (that is, the higher the reward or closer the proximity to reward, the higher the level of DA), suggesting that DA levels scale with the path distance to a fixed extent that depends on the relative reward value \citep{howe2013prolonged}.

        Such gradual increases in DA with proximity to goal were further investigated in a computational model \citep{morita2014striatal}, which concluded that the ramps may be brought about by a decay of learned values. Recall from Sec.~\ref{sec:phasic} we set aside the discount term $\gamma$ to focus on the single-outcome myopic case. To understand the relation of ramping to RPE, this term must be reinstated with $\gamma > 0$, such that an RPE is generated not only upon receipt of actual reward, but at every state transition, whenever there is a discrepancy between the value of the state entered and the previous state. In this manner, as an agent moves through a sequence of states of monotonically increasing value en route to the goal sycg as successive positions through a maze, each transition encodes its own small positive RPE. As a result the model predicts that the ramp reflects such a gradual increase in RPEs. Aligned with this view is a more recent study \citep{kim2020unified}, which utilised head-fixed mice in a virtual-reality environment to perform tasks involving ``teleportation'' (teleporting the mice through the virtual space closer to reward) and speed manipulations. The results of these experiments demonstrated that slowly fluctuating (ramping) DA signals on the timescale of seconds encode RPEs similar to phasic DA, rather than value.

        The difference between modelling the ramp as driven by RPE versus expected reward can be quite nuanced. For instance, consider a situation where the agent believes it should have received a reward already, and so the more time that passes without one the larger the RPE becomes and hence the larger the ramp. How can we distinguish this from a situation where the agent believes they are getting closer and closer to a reward and so the expected value continually increases as the time to reward diminishes? It may be that in the RPE case, if the reward does not arise after its usual time, then the ramp continues to increase, but in the case of expected value, if the reward does not arise at the usual time, then the expected value decreases and hence the ramp decreases.

        A substantial empirical effort to explore the DA ramp, involving rats undertaking an n-choice task \citep{hamid2016mesolimbic}, speaks to this question of RPE versus expected reward, albeit via a different empirical route than direct manipulation of reward timing. In this study, comparisons of empirical data with computational models found that the ramp was much more closely associated with a value function than with canonical RPE as suggested in \citep{morita2014striatal}. Indeed, upon analysing each segment of the fast-scan cyclic voltammetry signal, it was found that increases in DA corresponded with definable state transitions, such as visual stimuli (``light on''), positioning within the task apparatus (entering trial port), go cues, and reward cues, rather than a signal that increased independent of the animal's circumstance, consistent with value-tracking rather than error-accumulating processes. These findings highlight the importance of moving beyond myopic frameworks to temporally extended models of state transitions in considering the role of the ramping signal, and point to reward omission or delay manipulations as a further direct test of the account offered here.

        Extending this emphasis on temporally and contextually structured value representations, a recent study \citep{krausz2023dual} examined how DA signals tracked reward value during free navigation through a complex maze whose topology changed across sessions. As the animals moved through the maze towards the reward ports, DA levels ramped up in proportion to the estimated value at each location (based on distance to reward), consistent with propagation of a place value signal. The authors found evidence for two distinct value-update processes: a model-free local propagation mechanism in which the value estimate for states along the visited path increased incrementally across trials, and a model-based global inference mechanism in which the value estimates changed for states that were not directly visited during the trial but which were part of the maze topology (i.e., inference of value for untried paths). 
        
        Taken together, whether ramping encodes value or RPE, the general consensus seems to be that ramping is in some manner involved in temporal difference learning. As we have described, empirical data implicates DA ramping in various roles in temporal difference learning, in motivation, and in movement and timing of actions. As with the possible origins of the ramps, there is no reason that these functions need be mutually exclusive. Indeed it is possible that multiple roles of DA ramps are employed across different timescales \citep{collins2016dynamic}, and in different parts of striatum \citep{mohebi2024dopamine}. Of course, having moved to an episodic framework, the conceptualisation of rigid action channels now appears insufficient to explain state value updates. Specifically, we are drawn to the question of how different states may be dynamically represented in the striatum, and the manner in which the DA signal is coordinated to such changes in representation to encode the necessary inferred updates. It is the question of how this spatio-temporally distinct DA-encoded information is integrated to influence decision-making that we will address in the next and final section of this work.
        
\section{Intrastriatal integration of dopamine-encoded information}
    \label{sec: instratriatal integration}

    The striatum is often conceptually segregated into three anatomical regions: the dorsolateral (DLS), dorsomedial (DMS), and ventral (VS) striatum (see Sec.~\ref{sec:neuroanatomy}). Each region is considered to have distinct functional roles in behavioural modulation. There is also a growing interest in the distinct functional role of a fourth region, the tail of the striatum (TS), although much less is understood about this area than the canonical three. The biological reality is somewhat more complex than this compartmentalisation would suggest, however, with the anatomy of cortical projections to different locations in the striatum suggesting more continuity rather than discrete categorisation \citep{haber2016corticostriatal, basile2021striatal}.  Nevertheless, spatial segregation represents a useful convenience that aligns with evidence from behavioural experiments, and hence we shall use it here. 
    
    The dorsolateral striatum (or equivalently putamen in primates -- see Sec.~\ref{sec:neuroanatomy} for discussion of functional homology between hominoidea and rodentia) with its inputs from the somatosensory and motor regions of cortex, is thought to be associated with habit formation \citep{haber2010reward, haber2016corticostriatal, balleine2010human}. That is, given a certain stimulus (e.g., a cue to start a trial in a bandit task), a habitual motor response to that stimulus may be learned (e.g., pressing a certain lever that historically has led to reward delivery in the bandit task). DA in the dorsolateral striatum enables facilitation of such automatic behaviours by providing updates to the stimulus-response associations through its role in plasticity modulation of the corticostriatal synapses. The dorsomedial striatum (or the caudate in primates) is associated with cognition and goal-directed learning \citep{haber2010reward, haber2016corticostriatal, balleine2010human}. It receives inputs from the hippocampus that encode spatio-contextual disambiguation, as well as visual and auditory information from cortex. Thus, it is in the dorsomedial striatum where DA-modulated updates to action values are thought to occur, enabling adaptive behaviour and planning. The ventral striatum (NAc in primates) receives inputs from prefrontal cortical and limbic structures, and is implicated in reward processing, motivation, and emotional regulation \citep{haber2010reward, haber2016corticostriatal, balleine2010human}.

    In the rest of this section we will attempt to disentangle the perplexity of what is perhaps the most fundamental question in basal ganglia DA research, namely: how is DA-encoded information across the functionally diverse striatum integrated to drive immediate behaviour? The behavioural equivalent of to this problem is understanding how motivation, goal-directed learning, and habitual actions interact to drive the moment-by-moment conduct of an agent.         

\subsection{Physiological and anatomical diversity}
\label{sec:anatomical diversity}
    Evidence for functional heterogeneity in DA signalling can be grouped into two (not mutually exclusive) sources: heterogeneity in the DA neurons themselves, and heterogeneity in the striatal tissue they innervate. We consider each in turn before returning to how far the two can be separated.
    
    Whilst it is conventional to categorise DA neurons into the three clusters (VTA (A10), SNc (A9), RR (A8)) described in Sec.~\ref{sec:DA pathways}, genetic studies using single-cell genomic profiling have revealed a much broader heterogeneity of DA cells, with at least six molecularly distinct subtypes across the midbrain \citep{poulin2014defining}. Indeed, a more recent study \citep{kamath2022single} sampling over 22,000 DA neuron profiles found 10 distinct subtypes within the SNc alone, with anatomical distributions that follow a remarkably linear gradient across the dorsal-ventral midline. The lateral SNc in particular has also been shown to have differential gene expression compared to the medial SNc \citep{duke2007medial}.
    
    Aside from the canonical reward prediction errors (RPEs) as described in Sec.~\ref{sec:phasic}, DA has also been shown to encode prediction errors that are task-irrelevant or independent of value, such as action prediction errors \citep{greenstreet2025dopaminergic} and sensory prediction errors \citep{takahashi2017dopamine, costa2025striatal}. These different signals appear to originate in distinct midbrain populations: RPE in the VTA and medial SNc, action prediction errors in the lateral SNc, and sensory prediction errors in the VTA. Whilst some studies support the idea that these different types of prediction error are localised to different parts of the striatum in line with their functionality, the evidence is not so clear cut: RPE-like transients, for example, are found across the striatum, as discussed below.
    
    Turning to the striatal side, there is also evidence that the tissue itself differs in how it handles DA. Diversity within the kinetics of DA transmission (i.e., release, clearance and mass transport in the extracellular space) across dorsal striatum has also been reported, with one study identifying five distinct kinetic responses \citep{taylor2015kinetic}. Recording sites were first classified as fast or slow using a brief test stimulus (200 ms external current input of 250$\mu A$ at 60 Hz), and responses to a longer (3 s) stimulus then revealed four fast types (type 1: linear rise; type 2: continuous but non-linear rise; type 3: peak before the end of the stimulus; type 4: biphasic) alongside one slow type (initial lag followed by facilitation). When recordings were mapped along one track through medial dorsal striatum and one through lateral dorsal striatum, the medial track was predominantly slow and the lateral track was predominantly type 4 (fast, biphasic), indicating that this kinetic diversity is expressed selectively across functionally distinct subregions; types 1--3 were not assigned to particular subregions.
    
    A recent fMRI study found a strong correlation between DAT concentration revealed with single-photon emission computed tomography and the blood-oxygen-level-dependent fMRI signal measured at rest \citep{oldehinkel2023gradients}. Working on the assumption that fMRI can be used as a correlate for DAT levels, the authors showed (in line with the original DAT SPECT imaging) that DAT exists on a gradient across striatum, with the highest concentration at the VS and the tail of striatum, and lowest at the caudate (DS). While the authors suggest such differences in DAT may represent differences in the density of dopaminergic projections, due to DAT being present in the terminals of DA neurons, there is no direct mapping of DAT concentration to DA neuron density per striatal region. Whether the DAT concentration is independent of or a property of DA neuron density, this finding supports the idea of DA heterogeneity across the striatum.
    
    Further evidence for striatal differences comes from \cite{mohebi2024dopamine}, who found that DA transients reflecting RPE exist on a temporal gradient across the striatum, accelerating from VS to DMS to DLS. The authors suggested that this difference in timescales results in distinct functional properties for DA transients across the striatum. In line with the theory that DLS is involved in learning habitual stimulus-response associations that typically do not account for future outcomes of actions, transients in DLS are brief and short-lived. In VS, transients are slower, which aligns with the idea that a more slowly changing state is required to implement behaviour over a longer duration associated with motivation \citep{mohebi2024dopamine}.
    
    A third, postsynaptic possibility is that the downstream effects of DA differ across striatum. A computational study assessing dopaminergic spike-timing-dependent-plasticity mechanisms investigated the optimality of different rules for value estimation and action selection \citep{sosis2026distinct}. The authors found that no single plasticity rule was well-suited to both tasks, suggesting that different tasks may require different plasticity rules, and speculating that these may vary across the striatum. Indeed, taking into account the anatomical heterogeneity of DA neurons and their behaviour, such a theory may be well placed to explain why DA function varies topologically.
    
    Taken together we can see that there are two main sources of functional heterogeneity in DA. Firstly, DA neuron subpopulations appear to encode distinct types of prediction errors: RPE in the VTA and medial SNc, action prediction errors in the lateral SNc, and sensory prediction errors in the VTA. Whilst the projections of these subpopulations may be localised, as appears to be the case with action prediction errors, localisation is not the rule and is not strictly necessary for diversification of functionality. As we have seen, RPEs can be found across striatum. The second source of functional heterogeneity would appear to be the physiology of the striatum itself, as evidenced by the temporal gradient of DA transients across striatum in response to reward \citep{mohebi2024dopamine}, as well as the regional differences in DA kinetics and DAT concentration. Whilst it is possible that these differences in dynamics are encoded by DA neuron subpopulations projecting to different parts of striatum, the gradients in kinetics and DAT concentration suggest that striatal physiology may also contribute. However, as DAT is expressed in DA terminals, these differences may themselves reflect differences in DA neuron density, and the two sources cannot yet be cleanly separated. Finally, regional differences in plasticity rules remain a speculative third factor that the evidence above does not address.
        
    \subsection{Models of integration of DA signals across striatum}
        \label{sec:models of integration}
       
        DA encodes a plethora of distinct signals across the striatum. But how is this information integrated to drive momentary and long-term decision-making? A natural place to look for an answer is the anatomical pathways linking striatal regions to the midbrain DA neurons that innervate them, since these provide a route by which one region could influence the DA signal reflected by another. We therefore consider model of this kind in this section.
        
        One suggested mechanism for the integration of information from DMS to DLS is that of the so-called ``ascending spiral'' proposed by Haber and colleagues 
        \citep{haber2000striatonigrostriatal} at the turn of the century. In this model it is suggested that an open loop of unidirectional flow, $DMS \rightarrow SNr \rightarrow SNc \rightarrow DLS$, facilitates the transfer of information from DMS to DLS via progressive inhibition of DA neurons. In this system, DMS sends inhibitory projections to SNr that in turn inhibit SNc, thereby producing a net disinhibition of SNc and enhanced DA signalling to DLS from SNc. A recent study has however cast some doubt on the ascending spiral hypothesis by documenting the existence of a descending spiral, $DLS \rightarrow SNr \rightarrow SNc \rightarrow DMS$, of approximately equal strength, thereby suggesting the information flow may not be unidirectional. \citep{ambrosi2022striatonigrostriatal}. In the same study, data suggested that closed loops (eg. $DLS \rightarrow SNr \rightarrow SNc \rightarrow DLS$) may be better suited to support DA disinhibition, which would align with the findings that show disinhibition in VS primarily operates in closed loops \cite{yang2018nucleus}.
        
        In \citet{beeler2019synchronicity}, it is proposed that DA neurons may act to sample distinct information from afferents they receive from areas throughout the brain. In this framework, each individual DA neuron randomly samples a distribution of ongoing afferent inputs and performs a Bayesian calculation
        \begin{equation}
        \label{eq:bayes}
            P(E|I) = P(E)*\frac{P(I|E)}{P(I)},
        \end{equation}
        where $E$ represents an excitatory axis comprised of excitatory inputs that drive DA neuron activity (particularly burst firing), forming the prior or ``advocate'', and $I$ represents an inhibitory axis derived from striatum that gates DA cells, acting as the ``skeptic''. The posterior distribution on the left hand side of equation (\ref{eq:bayes}) represents the probability that an event reflects a genuine brain-wide organising signal, given the striatal inhibitory tone, and $P(I|E)$ represents the likelihood of a striatal inhibitory tone given the excitatory drives on striatum. $P(I)$ is the basal inhibitory tone, which diminishes the excitatory prior. The two $E$ terms are not strictly the same quantity, but serve the same function since both reflect activity across distributed processing that is funnelled to the midbrain and striatum for distinct purposes. The striatum receives many of the same afferents and, the authors propose, learns which combinations of activity are associates with positive outcomes. When such a combination arrives and the striatum releases its inhibition of the midbrain, the skeptic is weakened and the prior carries more weight. 
        
        In this manner, DA cells work to coordinate information from their various afferents by integrating excitatory and inhibitory signals into a probabilistic estimate of whether distributed processing is in agreement about an event, rather than conveying a single global prediction-error signal. At the population level, the selector acts as a summation of the posteriors across cells: when many neurons independently reach the same conclusion, their activity becomes synchronous and produces a temporally resolved phasic signal that reports consensus across parallel processing streams \citet{beeler2019synchronicity}. Integration is therefore achieved by agreement across the DA population. Whilst this theory provides a plausible mechanism for how diverse information from across different areas of the striatum may be integrated, it is in tension with the evidence for different kinds of prediction errors encoded by subsets of DA neurons in distinct anatomical areas (see Sec.~\ref{sec:anatomical diversity}). It should be noted however that the authors present this as a conceptual sketch and note that how such a computation would be implemented in neural circuitry remains open.

        A historical precursor to suggest how striatal areas may communicate is the actor-critic reinforcement learning architecture first formalised computationally by Sutton \& Barto in the late 20th century \citep{sutton1998reinforcement}. In this framework, the actor (DS) makes decisions according to a learned policy, and the critic judges the value of the decision. Thus it is suggested that the critic (VS) calculates the RPE, which is then broadcast to the actor (DS) to reinforce actions and also back to the critic to update the value \citep{odoherty2004dissociable}. While this model has been greatly influential, it does not account for all of the information encoded across the various areas of striatum and it does not account for the arbitration between habitual and goal-directed behaviours.
        
        Taking into account the topology of the striatum and what DA has been proposed to encode within it, there appears to be a polar configuration: value and reward-based encoding at the VS \citep{odoherty2004dissociable}, and aversion/avoidance at the TS \citep{menegas2018dopamine}. In between these two poles we have DMS, which is involved in cognition-based goal-directed computations \citep{yin2005role}, and DLS, which accounts for short-term and habitual learning of actions \citep{yin2004lesions}. It is intuitive to frame this functional organisation in terms of questions. At the VS we ask, ``Is this action valuable and will it lead to a reward?'', at the TS we ask,  ``Is this action harmful and should I avoid it?'', at the DMS we ask, ``Does this action align with my goals?'' and at the DLS we ask, ``Is this action consistent with cortical commands and with my past behaviour?''. 
        
        As a null hypothesis, we may suppose that there is no communication between striatal subregions at the level of DA signalling. Under this view, each subregion resolves its own question independently, using its own inputs and its own DA-encoded prediction error, and the outcomes are combined only downstream, in the canonical decision-making pathways of the basal ganglia, with each subregion providing a weighted contribution to an action channel. The questions would be resolved simultaneously and separately by assessing real-time sensory data (VS, TS), cognitive data or data relating to an internal world-model (DMS), and both sensorimotor and history-dependent data about the specific action (DLS). 

        \begin{figure*}[htb]
            \centering
            \includegraphics[width=1\linewidth]{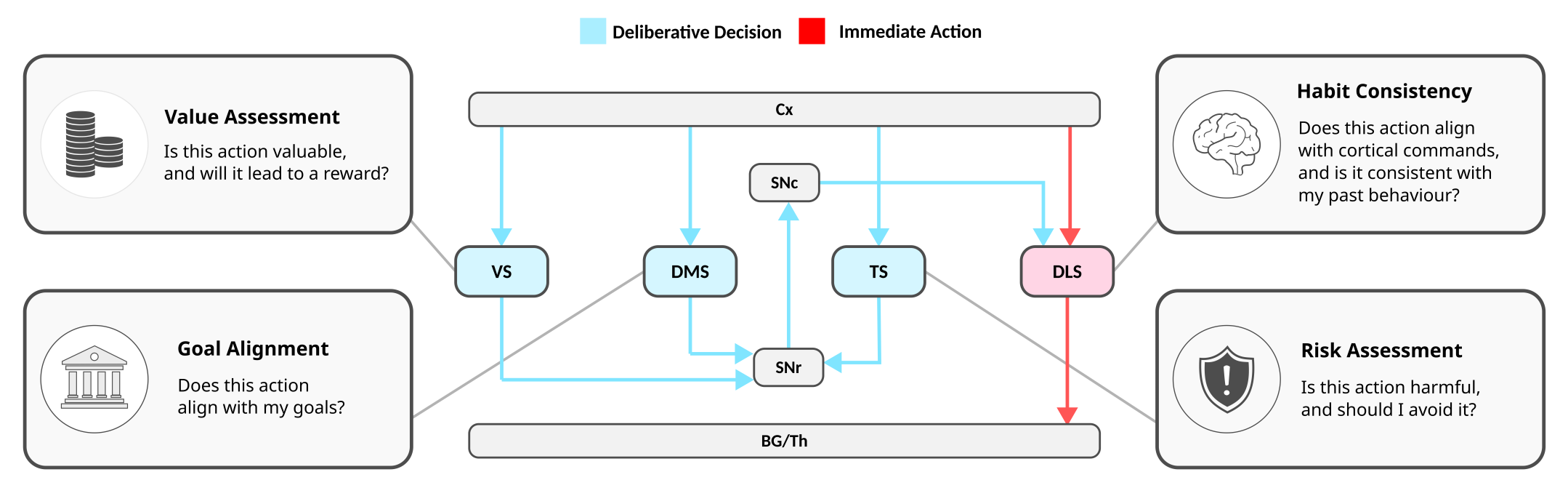}
            \caption{DLS as a central hub for integration of intrastriatal information. During fast decisions, it is proposed that the agent depends predominantly on habitual behaviour or pre-existing biases towards certain actions as encoded in the corticostriatal synaptic weights in DLS (red pathway). During more prolonged or deliberative decisions, information regarding value, goals, and risk from VS, DMS, and TS, respectively, is integrated in the SNc via the SNr to provide a more well informed decision, influencing the DLS action selection via nigrostrial projections from SNc. Note that arrows represent directionality of information transmission. Note that the connections illustrated are not exhausted and have been minimised for clarity of model in question; in particular it should be noted that each striatal region also forms its own CBGT loop as illustrated in Fig.~\ref{fig:cbgtbandit}(b).}
            \label{fig:intrastriatal_model}
        \end{figure*}
        
        Note, however, that in this framework the role of DLS is somewhat redundant since history-dependent information could be encoded in the other parts of striatum without the need for a separate module per se. Thus we propose a hypothesis that incorporates elements of both hierarchical learning and the ascending spiral model. We suggest that whilst VS, DMS, and TS perform their aforementioned computations in parallel, these three modules then transfer data to the DLS, where action selection takes place. In this manner DLS may serve as an computational layer for embedding the value, aversion and goal related data coded in VS, TS, and DMS, respectively. Such a configuration would mean that when decisions need to be taken quickly, history-dependent weights in DLS would dominate the process allowing for rapid decision-making, whereas in more deliberative decision-making, more real-time information about the environment, homeostatic state, risk, and so on would be incorporated. 
        
        The arbitration presented in this dichotomy, between habitual actions and deliberative decision-making, has been interpreted as competition between two systems \citep{daw2005uncertainty, daw2018we}: model-based reinforcement learning, posited to take place in prefrontal cortical regions and DMS, and model-free reinforcement learning such as the temporal difference learning (see Sec.~\ref{sec:the role of dopamine in decision-making}) posited to take place in DLS. Indeed, our hypothesis supports such a conceptual framework, since we may suppose that the pathway for immediate actions (see red arrows in Fig.~\ref{fig:intrastriatal_model}), which is contingent on history-dependent corticostriatal synaptic weights in DLS, represents model-free learning, whereas the deliberative pathway (see blue arrows in Fig. \ref{fig:intrastriatal_model}), which we posit to transfer a continuous stream of information from VS, DMS, TS, may represent model-based learning. Model-based reinforcement learning methods essentially develop predictions of long-term outcomes by linking together short-term estimates about the immediate consequences of each sequential action \citep{daw2005uncertainty}. The aim of model-based reinforcement learning is to determine the sequence with the highest expectation value. Of course, there may be many different potential outcomes depending on the exact sequence of actions, and so consequently such methods are computationally expensive.
        
        One key distinction between our model and dual-system models is that we do not propose a clear division between the two systems and a direct competition between action values, but rather an overlapping system. Indeed, there is empirical evidence to support the idea that such an integrated computational architecture as proposed aligns with the biological reality \citep{daw2011model}. We suggest specifically that during action selection, model-free values are delivered via the effect of corticostriatal synaptic weights on the firing rates of SPNs in DLS. The values encoded by the model-based system are effectively delivered to the same SPNs responsible for action selection in DLS by nigrostriatal modulation of the excitation of those neurons, via the aforementioned pathways. Of course, such a mechanism requires the assumption of spatially compact action channel clusters \citep{barbera2016spatially} and targeted nigrostriatal projections to them to prevent a blanket increase in excitation across DLS. Since the value delivered via the nigrostriatal pathway will take longer to arrive, during short decision times, the model-free learning system will dominate. When decision times are longer, the model-based learning system will have more influence, which we might expect to scale somewhat proportionally to the length of the decision time. In this manner, the values of actions computed in the model-based and model-free systems are not in direct competition with each other, but are rather integrated together.

        This high-level hypothesis is, of course, speculative and still leaves open some important questions.  For example, how is information from DMS, VS and TS transferred to DLS for action selection? As per the ascending spiral theory of Haber and colleagues \citep{haber2000striatonigrostriatal}, there is a plausible pathway from DMS to DLS via the SN. Given that VS and TS are also known to project to SNr \citep{lynd1994primate, tulloch1978topographical}, it is possible that the SN itself acts as a hub of integration by the same system of progressive disinhibition of DA neurons in SNc by the SNr, before relaying this consolidated information to DLS via the SNc (see Fig.~\ref{fig:intrastriatal_model}). In principle, given that DA modulates excitability of SPNs, such nigrostriatal signalling could help shape action selection.
        
        Such a view also aligns with the actor-critic model whereby value-encoded information in the VS is sent to DS via DA. This idea is furthermore supported by the observation that VS and TS receive the majority of their DA projections from VTA and lateral SNc, respectively, whereas DLS receives projections from the medial SNc. Such a segregation is necessary for projections of distinct types of prediction errors in each subregion yet does not negate the possibility that the respective projections to SNr from each striatal area are also consolidated via projections to medial SNc.
        
The activity and DA predictions are therefore two readouts of the same mechanism, namely the time-dependent engagement of the deliberative pathway. Consistent with this, DA transients reflecting RPE have been found to accelerate from VS to DMS to DLS \citep{mohebi2024dopamine}, although this gradient does not test the dependence on decision time predicted here, so further task-specific investigation is warranted.        One testable prediction of this model is that lesions to striatal regions outside of the DLS would impair learning of novel tasks but would not be a detriment to that which has already been learned. For instance, we would expect that if an agent learns the optimal action to select in an n-choice task before lesioning, their reward rate would not be affected upon lesioning VS/DMS/TS if the reward probabilities of the actions remained constant. Indeed, this has been demonstrated previously \citep{miyachi1997differential}. With changes in  action probabilities, however, we would expect the agent to have a reduced capacity to learn the preferred action, with the severity dependent on which region(s) have been ablated. Of course, any empirical results aligning with this prediction would not provide conclusive evidence. Complete falsification of any such hypothesis arguably requires multicellular recordings of neurons across each involved region. Whilst a recent study has shown that this is achievable \citep{international2025brain}, such experiments are at present limited to a few highly specialised labs. Nevertheless, computational models of spiking neural networks of the basal ganglia are becoming increasingly biologically realistic \citep{clapp2024cbgtpy}, and \textit{in-silico} studies would surely aid in our understanding and help inform any such future \textit{in-vivo} experiments.

        Another testable prediction is that we should expect a significant difference in the population activity of DLS neurons as compared to DMS/VS/TS neurons depending on the situation. In a self-timed decision-making setting, such as an n-choice task where the agent can select an action freely without a time limit, we should expect that there will be a relatively high amount of activity in DMS/VS/TS as the agent deliberates over all the possible consequences of the action as regards to alignment with internal goals, reward expectation, and risk. On the other hand, when the agent is performing a trial in which they have already learned the optimal action, we should expect faster decision times, and much less activity in DMS/VS/TS as compared to DLS. Indeed regional differences in activity between novel and learned actions have been demonstrated \citet{miyachi2002differential}. The model links this activity pattern directly to DA. Regions engaged in deliberation integrate internal data in addition to external stimuli over time, so the DA signals that update them should unfold on slower timescales, whereas DLS, which is primarily modulated by external stimuli and stored weights during fast decisions, should show faster DA dynamics. The activity and DA predictions are therefore two readouts of the same mechanism, namely the time-dependent engagement of the deliberative pathway. Consistent with this, DA transients reflecting RPE have been found to accelerate from VS to DMS to DLS \citep{mohebi2024dopamine}, although this gradient does not test the dependence on decision time predicted here, so further task-specific investigation is warranted.

        It should be noted that the framework outlined here has some similarities with the proposed DopAct model \citep{bogacz2020dopamine}. In that model, DA neurons projecting to different parts of striatum encode different prediction errors: reward prediction errors and prediction errors encoding the difference between desired and expected reward in the goal-directed system, and action prediction errors in the habitual system. Early in training, actions are predominantly selected by the goal-directed system. The executed action then serves as the teaching signal for the habitual system: when the action predicted by the latter differs from the actual action selected, an action prediction error drives corticostriatal plasticity, thereby causing the habitual system to make increasingly accurate predictions as to the actions the goal-directed system selects. In this manner, the goal-directed control shapes habitual behaviour indirectly through the actions it generates, thus providing a mechanism whereby goal-directed learning can shape habitual action-selection. 

        In summary, a recurring question across these models is how DA signals computed in functionally distinct striatal regions are combined into a single action. The ascending spiral provides an anatomical route by which one region can shape the DA signal received by another, the actor-critic architecture suggests a direction of flow from VS to DS, and consensus accounts such as that of \citet{beeler2019synchronicity} offer a mechanism by which the DA population integrates distributed evidence. DopAct similarly separates goal-directed and habitual systems by the type of prediction error they receive, but addresses how habits are learned, whereas our hypothesis addresses how the two are blended at the moment of choice. Our proposal draws on these elements: parallel computation in VS, TS and DMS, convergence on DLS via the SN, and a balance between stored habitual weights and incoming deliberative information that depends on decision time. Integration across the striatum may therefore be better understood as a timing-dependent blend of habitual and deliberative information in DLS than as competition between independent systems.
        
\section{Discussion}

     In this review we have asked how DA shapes decision-making in the basal ganglia, from the neuroanatomy of DA and its mechanistic impact on the decision-making pathways via spatial and temporal dynamics, through to its effects on behavioural output. Three messages emerge. First, DA is not a single, uniform signal: it varies in the neuron subpopulations that release it, in the kinds of prediction error it encodes, and in how the striatal tissue it innervates handles it (Sec.~\ref{sec:anatomical diversity}). Second, this heterogeneity makes integration across the striatum the central unresolved problem, because none of the existing models, namely the ascending spiral, the actor-critic architecture, and consensus accounts of DA, fully accommodates it (Sec.~\ref{sec:models of integration}). Third, we proposed a hypothesis that addresses this gap: VS, TS and DMS compute value, aversion and goal-related information in parallel and transfer it via the SN to DLS, where it is blended with stored habitual weights in proportion to the time available for the decision. Under this view, what DA does depends on where it acts and when, and decisions arise from how regional signals are combined rather than from any single DA signal. Alongside this, we proposed mechanisms by which RPE may be computed in the SNc and by which tonic DA may regulate the speed-accuracy trade-off. This work is by no means exhaustive, and where the scope of this paper did not allow a more detailed discussion we have provided references that we hope will be useful. Above all, we hope to have provided enough of a review and synthesis of the open problems at the frontier of DA research to suggest key questions for future investigations.
     
\subsection{Limitations}
    We have focused on DA within the basal ganglia -- that is, DA originating from the nigrostriatal and mesolimbic pathways -- and its role within the wider cortico-basal ganglia-thalamic decision-making circuitry. It is worth noting, however, that there is also a large, somewhat parallel body of literature on decision-making within the context of cortical circuitry \citep{krawczyk2002contributions, hunt2021frontal} most commonly associated with model-based learning \citep{daw2005uncertainty}, which DA impacts via the mesocortical pathways \citep{seamans2004principal, ott2019dopamine}. Indeed, research on the subject of decision-making and the role of DA is most often confined to one camp (basal ganglia) or the other (cortex), but a complete understanding will require a unifying theory that bridges both.
    
    In our discussion of the electrophysiology and signalling dynamics of DA, we provided a mechanistic account of the ways in which DA is released, regulated, and acts on the neurons that in turn provide inputs back to the DA-releasing sources. We have discussed acetylcholine and how it affects DA dynamics, but it is important to note that there exist a multitude of other neurotransmitters that are also thought to play significant roles in the regulation of DA and in decision-making processes  in general. Perhaps most notable of these is serotonin. Studies have shown, for instance, that serotonin tonically inhibits DA release, that serotonin and DA have opposing affects on fatigue and avoidance learning, and that DA and serotonin may act collaboratively in some settings such as co-release during controllable punishment \citep{boureau2011opponency}. Further complicating matters is the finding that endocannabinoids \citep{peters2021modulating} and norepinephrine \citep{mansari2010relevance} also have modulatory effects on both DA and 5HT.
    
    It is crucial then that investigations be guided not only by neurophysiological experiments, but also by theoretical attempts to outline a more complete picture of the network dynamics that underlie decision-making in the basal ganglia including such interactions between the various neuromodulators. Efforts to elucidate the synergy between the different neuromodulators and their underlying mechanisms have been pursued by the Cragg lab and others in recent years \citep{cragg2025axonal}. But there has been less progress on bridging up from neurotransmitters to behavioural outputs since the pioneering work of Kenji Doya at the start of the century \citep{doya2002metalearning}. Of course, such modelling work is subject to the aforementioned limitation of our incomplete knowledge of interactions between different neuromodulatory systems.
    
    In the introduction to this work, we highlighted the frequent appearance of DA as the main protagonist in explanations of neuropathological conditions and behaviour. As we have seen, DA indeed plays a crucial role in the dynamical systems of the basal ganglia, but as we have made clear, it is but a single component in a highly complex system.  We have used the canonical model of the CBGT pathways as an explanatory framework to illustrate the role of DA in decision-making. It should be noted, however, that whilst this perspective is still widely relied upon at the frontiers of research \citep{frank2025adaptive, yu2026dynamic, clapp2024cbgtpy, vich2020corticostriatal, rubin2021credit, wang2024dopamine}, it has its limitations. In particular, the construct of the indirect pathway from striatal iSPN neurons to the GPe has been the subject of increasing controversy. This is largely as a result of the finding that the iSPN-GPe projection is reciprocal \citep{fujiyama2016single, mallet2012dichotomous}, with a subpopulation of GPe neurons projecting back to striatum (see Fig.~\ref{fig:cbgtbandit} (b)). Nevertheless, iterations of the canonical framework have been adapted to account for this reciprocity \citep{giossi2024rethinking}. It is also worth noting that whilst many \textit{in-vivo} and \textit{in-silico} studies support the CBGT construct, there are findings that appear to conflict with the model \citep{cui2013concurrent}, evidence that the pathways may serve purposes beyond action selection \citep{yttri2016opponent}, and alternative theories of the basal ganglia's functional architecture for action selection \citep{gurney2015new}.
    
    We used the n-choice task as a means of explaining the mechanisms by which DA acts and its functions within the context of reinforcement learning and action selection. Whilst the microscopic dynamics of DA are broadly speaking task-independent, it is worth mentioning that on a macroscopic scale, the impact of DA does vary across tasks. For instance, in the stop-signal task, DA is implicated in modulation of response inhibition \citep{ghahremani2012striatal}, in maze tasks it is involved in place learning \citep{lex2011role}, and in working memory tasks it has been implicated in encoding motivational state \cite{sarno2022dopamine}.
        
\subsection{Open questions \& future directions}
    It has long been observed that phasic DA during reward events reflects RPE, and recent studies \citep{mikhael2016learning, wang2024dopamine} have proposed that the expected reward component of the RPE calculation may be encoded in the difference of the dSPN and iSPN corticostriatal synaptic weights. Yet how RPE itself is calculated within the system remains an open question. Here we suggested a method by which RPE may be determined in the SNc as a result of dSPN-SNc, iSPN-GPe-SNc, and PPN-STN-SNc activity. Further \textit{in-vivo} experimental and computational work could falsify this claim, for instance by using ablation of the hubs which project to SNc and a comparison of the resulting signals. Such studies may also be useful to shed light on the evolution of the ramping signal and whether RPE indeed contributes to it.
        
    Taking into account the mechanisms by which tonic and phasic DA affect striatal neurons, we presented a hypothesis in which tonic DA is central to a homeostatic mechanism that regulates the speed-accuracy trade-off. Such a hypothesis could be quite easily tested \textit{in-vivo} and \textit{in-silico} by means of blocking the autoreceptors of the DA neurons, which the model predicts would lead to a decrease in overall reward rate (due to a diminished ability to discriminate between values of actions) and possibly erratic behaviour, psychomotor agitation, or hyperactivity (due to continuous stimulation of dSPNs). 
    
    Technological improvements in measurement of DA have revealed the phenomenon of ramping, typically  before rewards. Two fundamental open questions arise: (1) what are the origins of DA ramping, and (2) what is the function of DA ramping? In the case of the former, a couple of potential solutions exist, with empirical evidence suggesting that ramping in the extracellular DA signal can be accounted for by ramping in cholinergic neurons \citep{mohebi2023accumbens} or by firing patterns of DA cells \citep{kim2020unified}. What remains to be determined is the proximal cause of these effects themselves; that is, what causes ramping in cholinergic or DA neurons? Answers may well shed light on the function of DA ramping. Direct observation of activity from afferents to DA neurons that aligns temporally with the ramping signal may provide a strong empirical basis for one of these suggestions, and on the other hand, a simulation-driven investigation to derive such a correlation may also help to rule out or lend evidence to one postulate or another. What is certain is that continued collaboration between experimentalists and theorists is necessary for efficient determination of the causal mechanisms which underlie this phenomenon. Of course, it is important to note that any such answer may be context dependent; just as the function of phasic DA varies depending upon the striatal region wherein it acts, and just as tonic DA has been implicated in functions as diverse as tracking reward rate and modulating the speed-accuracy trade-off, ramps too can likely be ascribed different functions depending on the experimental paradigm. 
    
    The open problem of intrastriatal integration of DA-encoded information, appears much more complex and perhaps further from reach. How is DA-encoded information across striatum integrated to drive decisions on a momentary and long-term basis? Whilst the ascending spiral theory of Haber et. al \citep{haber2000striatonigrostriatal, haber2016corticostriatal} has served well as a working hypothesis, contradictions from empirical studies show that there are clear gaps in our understanding, as exemplified by the finding that a descending pathway of equally substantive connectivity exists \citep{ambrosi2022striatonigrostriatal}. We speculated here on a hypothesis in which the DLS acts as a central region through which information from across the striatum is routed. This hypothesis accounts for the cross-regional variations in functionality of the DA signal across striatum and provides an explanatory framework for understanding how such information is integrated to drive decision-making on a short-term and long-term basis. As with the ascending spiral model, one gap in this hypothesis is that it fails to account for the aforementioned descending pathway. Another future direction then which would be highly informative to both theories is computational and in-vivo investigation into the role of the descending pathway.
   
    \subsection{Conclusion}
    
    Studies in the field of DA research continue to frequently break ground, and new observations can be difficult to harmonise with prior theory and assimilate into a clear framework addressing the dynamics and functions of DA in the basal ganglia. Here we have provided a reconciliation of the literature on a set of DA-related topics that we see as crucial, with a focus on synthesising the objective evidence as to the mechanisms of DA action within the basal ganglia. We also proposed a neural mechanism for the calculation of RPE, suggested how tonic DA may be well placed to resolve the decision-making paradigm of the speed-accuracy trade-off, and proposed a novel framework for intrastriatal integration of DA-encoded information.

\section*{Funding}
AOH and CV are supported by the PCI2023-145982-2 project funded by MCIN/AEI/10.13039/501100011033 and cofunded by the European Union as part of the CRCNS program.  TV and JER are partly supported by NIH award R01DA059993 and NSF award 2605630, also as part of the CRCNS program. 

\section*{Declaration of competing interest}
The authors declare this work was undertaken in the absence of any financial or commercial involvement which could possibly be construed as a conflict of interest.

\section*{Acknowledgements}
The authors would like to thank the members of our transatlantic research group -- in particular Eric Yttri for his comments on the late version of this manuscript -- for their continuous valuable feedback, as well as attendees of the 2026 Dopamine Society meeting -- in particular Allison Hamilos for informative discussions on ramping, Alex Sospedra for insights into intrastriatal functional heterogeneity, and Anthony Phillips for conversations on synaptic dynamics.

\end{document}